\documentclass[11pt]{article}
\usepackage[a4paper,left=25mm,right=25mm,top=23mm,bottom=24mm,headheight=14pt]{geometry}
\usepackage{amsmath,amssymb,array,booktabs,graphicx,microtype,xcolor,fancyhdr}
\definecolor{accent}{HTML}{005E5A}
\definecolor{ink}{HTML}{142C3A}
\usepackage[colorlinks=true,allcolors=accent]{hyperref}
\hypersetup{pdftitle={Calibrated finite-shot energy estimation in molecular subspaces},
  pdfauthor={Ginanjar Utama and Hermawan Kresno Dipojono}}
\newcommand{\head}[1]{\section*{\color{ink}#1}}
\newcommand{\smallhead}[1]{\par\medskip{\large\bfseries\color{accent}#1}\par}
\newcommand{\water}{H$_2$O}
\newcommand{\bh}{BeH$_2$}
\newcommand{\hf}{H$_4$}
\newcommand{\repo}{https://github.com/gutama/clifford_qc/blob/d07fa70acb54a07fb62c1712ec370529574b309c}
\newcommand{\record}[2]{\href{\repo/docs/restart/#1.md}{#2}}
\newcounter{tabno}
\newcommand{\tabno}[1]{\refstepcounter{tabno}\label{tab:#1}Table~\thetabno.}
\newcounter{figno}
\newcommand{\fignum}[1]{\refstepcounter{figno}\label{fig:#1}Figure~\thefigno.}
\begin{document}
\color{ink}
{\fontsize{24.88}{28}\selectfont\bfseries\raggedright Calibrated finite-shot energy\\estimation in molecular subspaces\par}
\vspace{3pt}
{\color{accent}Shared Calibration Uncertainty, Measurement Allocation, and Statistical Coverage\par}
{\bfseries\href{mailto:ginanjar.utama@gmail.com}{Ginanjar Utama}
and \href{mailto:dipojono@itb.ac.id}{Hermawan Kresno Dipojono}\\
\normalfont\small Department of Engineering Physics, Institut Teknologi Bandung, Bandung, Indonesia\par}
\textbf{Abstract.}
Reducing variance can make molecular energy intervals less reliable when bias persists. We study four operator banks whose Hartree--Fock reference makes every target classically computable. Enforcing equality within the spin sector reduced counting variance relative to preserving each Pauli coefficient. In simulations of \bh{} with IBM Boston readout rates, penalizing calibration sensitivity narrowed intervals around biased estimates. Combining the penalty with single-electron loss constraints reduced predicted root mean square error from 0.204 to 0.119 mHa relative to an unpenalized pilot refit. Nominal 95\% intervals covered the bank root in only 182 of 200 families. The constraints tolerated changes in the loss rate and left substantial bias under two-electron loss. Two exploratory IBM Kingston runs tested sensitivity to gate correction. Neither tested the loss constraints.

\smallhead{1\quad What controls accuracy?}
Our target $E_*$ is the lowest noiseless generalized eigenvalue of a fixed operator bank. On the Hartree--Fock (HF) determinant $|F\rangle$, every Pauli expectation is $0$ or $\pm1$. Thus all entries of the Hamiltonian and overlap and the root are known classically. This lets us measure errors and interval coverage against a known answer.

Quantum subspace expansion uses operator-generated trial vectors~\cite{qse}. Krylov methods can generate vectors by time evolution~\cite{kqse}. Overlap conditioning and sampling affect both~\cite{conditioning,sampling}. In hardware studies of sample-based chemistry and Krylov diagonalization, measured strings help construct the subspace~\cite{sqd,skqd}. Here the bank is fixed before sampling.

Let $H$ and $S$ be the projected Hamiltonian and overlap in a fixed bank. A pilot selects $v$ and a centering energy $s$. Fresh measurements estimate $R=v^\dagger(H-sS)v$ and $D=v^\dagger S v$. The reported energy and its error obey
\[
 \widehat E=s+\widehat R/\widehat D,\qquad
 \widehat E-E_*=
 \underbrace{E(v)-E_*}_{\text{direction selection}}+
 \underbrace{\widehat E-E(v)}_{\text{endpoint measurement}},
 \qquad E(v)=v^\dagger Hv/D .
\]
The second term includes calibration, state preparation and counting errors. Its sign can mask selection error. A small variance computed from the final histograms gives little information about systematic offsets shared across settings.

\textbf{Contribution.} We build on operator subspaces, shared word banks, a simulation toolkit and weighted precision planning~\cite{acase,dacase,package,weighted}. Here we allow coefficient transfers preserving the entire spin block, propagate common calibration errors through a separate endpoint, and test how those errors change coverage and the value of another shot. Section~10.3 tests where these gains fail.

The registered design is the repository protocol frozen on 14 December 2026 (commit d5a6f9e, Section~10.1). S8 separates planned and exploratory analyses. Intervals are pointwise without multiplicity adjustment.

\newpage
\head{1.1\quad Measurement pipeline}
Figure~\ref{fig:pipeline} follows one family through the study. The \hyperref[glossary]{glossary} on page~\pageref{glossary} defines the terms used throughout the paper.
\begin{center}
\includegraphics[width=\linewidth]{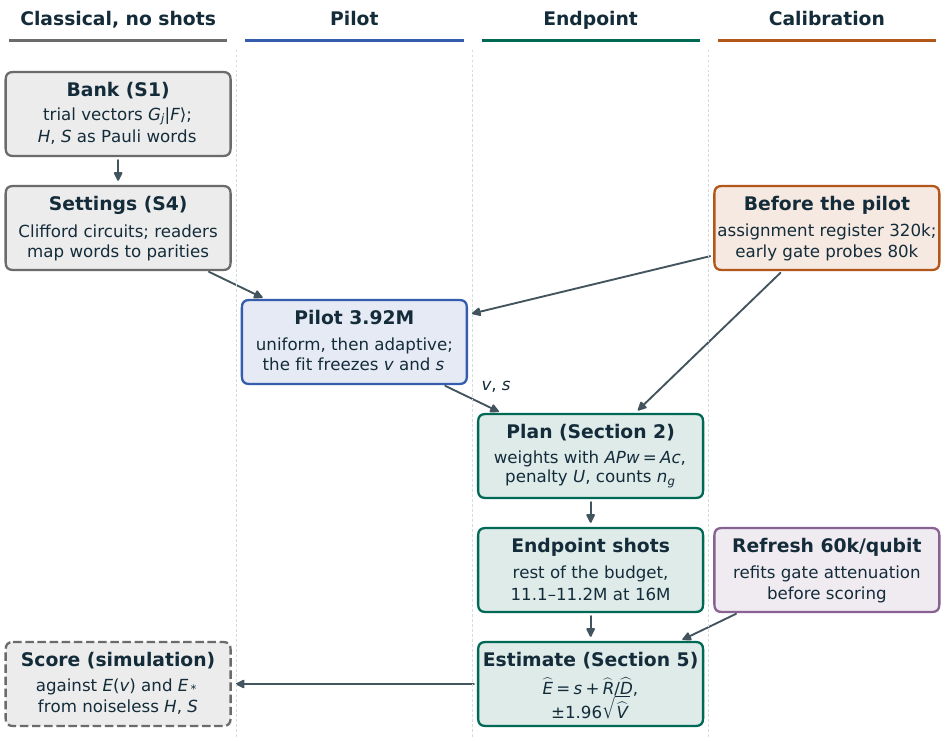}
\end{center}
{\small\textbf{\fignum{pipeline}} One family at 16M. Each box sits in the lane of the shots it spends. Colours follow the shot resources of Figure~\ref{fig:budgets}: pilot blue, assignment and early probes orange, refresh purple, endpoint green. Grey steps spend no shots. The dashed scoring step uses the noiseless bank and exists only in simulation. Arrows show which outputs later stages use. The script \texttt{pipeline\_figure.py} draws this figure.}\par

\textbf{Where each box is treated.} Section 2 covers the pilot fit and the plan, Section 3 the calibration and gate refresh, Sections 4 to 6 the estimate and its intervals, Section 7 the scoring against $E(v)$ and $E_*$, Section 8 how the four shot budgets trade off, and Section 9 the two hardware runs. S1 builds the banks and S4 the settings and readers.

\newpage
\head{2\quad Choosing a direction and measuring its energy}
\textbf{Pilot.} Two independent pilot halves each spend 980,000 shots uniformly over settings. A rank-aware Ritz solve supplies transition functionals $v_j^\dagger(H-sS)v_0$ for retained excited directions, with real and imaginary parts weighted by $1/\sqrt{\max(E_j-E_0,0.05\,\mathrm{Ha})}$. Estimated within-setting covariance guides another 980,000 shots per half, with one quarter of the adaptive surplus reserved for score ranges. Pooling both stages and halves by shot count guides selection only; the direction is frozen before endpoint sampling.

\textbf{Projection.} Each setting (S4) reads several Pauli words, and words appear in multiple settings. Let $P$ sum reader coefficients into words and $A$ have orthonormal rows spanning the word-to-matrix map restricted to the fixed-spin reference sector, built by grouping words by bit-flip mask and decomposing real and imaginary matrix actions. For pooled word counts $N$ and signed totals $t$, the pilot uses
\[
     m=A^\top(A\,\mathrm{diag}(N)A^\top)^{-1}At,
\]
minimizing $\sum_i N_i(m_i-t_i/N_i)^2$ over $\mathrm{row}(A)$ to determine $v,s$. This count-weighted fit ignores word correlations; generalized least squares would use their joint covariance.

\textbf{Endpoint.} Coefficient splitting distributes a Pauli coefficient over compatible groups using within-group covariance~\cite{split}. We relax wordwise conservation to equality of projected operators: for a target vector $c$ of $R$ or $D$, choose reader weights $w$ minimizing
\[
  \sum_g \frac{w_g^\top(C_g+\lambda_g L_g)w_g}{n_g}
       +\left\|U^\top w\right\|^2
       \quad\text{subject to}\quad APw=Ac .
\]
Here $C_g$ is joint score covariance, $n_g$ the setting allocation, and $L_g$ diagonal with entries equal to $\max(1,\text{half-range}^2)$. The ridge is $\lambda_g=\lvert g\rvert/[4(N_g-1)]$ clipped to $[0.025,0.35]$ for $\lvert g\rvert$ readers and pilot count $N_g$. $U$ scales early planning sensitivities by calibration SEs. A sparse dual solve uses setting-local precision blocks and a low-rank update; three refits redistribute shots by linearized ratio SD (two-shot floor, 5\% blend from the prior allocation). The original planner evaluates moments on ideal Hartree--Fock (HF) with fitted early gate noise and product readout, omitting joint endpoint mitigation and checking the projected target at each refit. On water, 16,811 words produce 108,019 readers over 1,344 settings.

\textbf{Separate $R$/$D$ solves.} For a shared positive-definite planning matrix $M$ at fixed counts and common full-row-rank constraint matrix $B$, minimizing $w^\top Mw$ subject to $Bw=b$ gives the linear map $w(b)=M^{-1}B^\top(BM^{-1}B^\top)^{-1}b$. For any fixed $\omega$, $w(b_R)-\omega w(b_D)$ therefore minimizes the same quadratic form for $b_R-\omega b_D$, giving a first-order justification for separate $R$ and $D$ solves whenever $M$ and $B$ coincide (including shared loss constraints with identity right-hand sides; Section~7.1). This does not imply optimal nonlinear RMSE or shot allocation.

\textbf{What the sector constraint permits.} Related symmetry reductions impose fermionic marginal ($N$-representability) constraints~\cite{rubin}, block-invariant symmetry shifts (BLISS)~\cite{loaiza}, or fluid fragments and Krylov operator shifts~\cite{fluid,lee}. Here $Pw=c$ is sufficient, and we may add any vector in $\ker A$ realizable on the existing compiled circuit readers without changing bases, while penalizing shared calibration sensitivities ($UU^\top$) and enforcing explicit loss diagonals. The shared plan isolates mitigation under one allocation and need not optimize each method. For sector projector $Q$, $Q\Delta OQ=0$; with an incoherent out-of-sector fraction $p$, expectations shift by at most $p\|\Delta O\|_{\rm op}$ (coherences may add cross terms; Section~7.1 treats the ratio).

\textbf{Why preserve the entire block?} Matching just the HF expectation would allow us to report its known value as a constant with zero variance. Sector equality preserves the ideal numerator and denominator for every state in the block. It imposes a common operator target even when the reference changes. It does not remove noise bias or the finite-sample bias of a ratio. Section~10.3 changes the endpoint state at fixed plans.

\newpage
\head{2.1\quad What does sector relaxation buy?}
We compare two ways of estimating the same numerator and denominator. Wordwise splitting requires $Pw=c$ for each. Sector splitting requires only $APw=Ac$. The latter can trade coefficients between distinct words that act identically on the reference sector. Its larger feasible set can lower the planning objective at a fixed allocation. The cost of estimating the ratio under the actual noise model remains an empirical question.

\textbf{Paired design.} In each of the 40 held-out families per bank we freeze the same pilot, direction, shift, learned assignment blocks, gate estimates and eligible readers. Both plans start from a uniform endpoint allocation and use the same three weight and allocation updates. Only the endpoint equality constraint changes. Each plan pays 16M shots including its own share of all calibration and pilot costs. This comparison includes the redistribution of endpoint shots induced by the constraint. It does not ablate sector projection in the pilot.

\textbf{Removing the last sampling draw.} For each plan we evaluate the exact noisy endpoint distribution in simulation. Let $\bar{E}=s+\bar R/\bar D$ be the ratio estimate formed from its expectations at the fitted calibration. Section 5 gives the first-order counting and calibration variances. We use the population score covariance for counting and retain the observed calibration frequencies for uncertainty propagation. We then remove endpoint loss alone, leaving the plan and calibration fixed, to obtain $\bar{E}_0$.
\begin{center}\small
\setlength{\tabcolsep}{4.2pt}
\begin{tabular}{llrrrrr}
\toprule
Bank & Constraint & Counting & Calibration & Loss shift & Bias vs.\ $E(v)$ & Pred.\ RMSE vs.\ $E_*$\\
\midrule
\water & Word & 4.5459 & 0.2218 & $+0.533$ & $+0.494$ & 2.346\\
 & Sector & 0.9355 & 0.0402 & $+0.221$ & $+0.167$ & 1.119\\
\addlinespace
\hf & Word & 3.2691 & 0.1799 & $+0.603$ & $+0.504$ & 1.962\\
 & Sector & 0.5426 & 0.0245 & $+0.219$ & $+0.195$ & 0.834\\
\addlinespace
LiH & Word & 0.0592 & 0.6139 & $+1.317$ & $+0.957$ & 1.226\\
 & Sector & 0.0174 & 0.3492 & $+0.128$ & $-0.045$ & 0.457\\
\addlinespace
\bh & Word & 0.0266 & 0.1076 & $+0.443$ & $+0.362$ & 0.550\\
 & Sector & 0.0036 & 0.0532 & $+0.279$ & $+0.230$ & 0.346\\
\bottomrule
\end{tabular}
\end{center}
{\small\textbf{\tabno{ablation} Constraint ablation.} The first two numerical columns are mean variances (mHa$^2$). Loss shift and endpoint bias are means of $\bar{E}-\bar{E}_0$ and $\bar{E}-E(v)$ (mHa). Predicted RMSE is $\sqrt{\mathrm{mean}[(\bar{E}-E_*)^2+V_{\rm shot}]}$ in mHa. The errors already include calibration fluctuations across families. Adding calibration variance again would count them twice.}\par

The ratio of mean counting variances (word over sector) is 4.86 on water, 6.02 on \hf, 3.39 on LiH and 7.37 on \bh. Paired 95\% percentile intervals from 10,000 family resamples are $[4.79,4.93]$, $[5.94,6.11]$, $[3.26,3.54]$ and $[7.24,7.50]$, respectively. These are conditional variance gains. They cannot be read as total shot savings when calibration dominates.

Why is the loss shift larger under $Pw=c$? For $G=\sum_jv_jG_j$, the estimator must reproduce $G^\dagger(H_{\rm mol}-s)G$ and $G^\dagger G$ even on an ionized input (S4). The neutral shift leaves a large positive residual there. At the noiseless \bh{} root the four residual diagonals are 0.422--0.465 Ha. Sector equality frees these diagonals. The optimized weights reduce the mean shift in all four banks, but the remaining $+0.279$ mHa on \bh{} motivates explicit protection (Section 7.1).

\newpage
\head{2.2\quad Are there unused readers?}

\textbf{Related work.} Overlapping groups let several circuits contribute to the estimate of one Pauli coefficient. Rowland et al.~\cite{rowland} bound the possible variance reduction and propose repacking existing groups. Huidobro-Meezs and Vargas-Hern\'andez~\cite{varsi} use approximate wavefunction covariances in variance-aware sorted insertion (VarSI) to initialize iterative coefficient splitting. Both results motivate checking how the choice of groups limits an estimator. We ask a narrower question after acquisition. Which target words can the recorded bit strings already measure? We hold every compiled circuit fixed and make no performance comparison with either algorithm.

\smallhead{An exhaustive circuit check}
Let $\mathcal W$ be the bank's nonidentity target words. For each Clifford $C_g$ we propagate all $2^n-1$ nonempty output parities backwards, independently of the compiler's stored reader list. Keep the signed triples
\[
 \mathcal D_g=\{(W,\sigma,m):\ C_g^\dagger Z^m C_g=\sigma W,\quad
 W\in\mathcal W,\quad \sigma=\pm1\}.
\]
This tests the actual diagonalizing basis. Commutation with an incomplete set of assigned generators alone would allow false positives. Writing $\mathcal R_g$ for the stored triples, the coverage for weights $a_g$ is
\[
 \kappa_{\rm read}(a)=
 \frac{\sum_g a_g|\mathcal R_g\cap\mathcal D_g|}
      {\sum_g a_g|\mathcal D_g|}.
\]
\begin{center}\small
\begin{tabular}{lrrrrr}
\toprule
Bank & Settings & Words & One reader & Verified triples & $\dim\ker(AP)$\\
\midrule
Stretched \water & 1,344 & 16,811 & 4,071 & 108,019 & 103,187\\
Stretched \hf & 433 & 2,719 & 1,054 & 10,222 & 9,614\\
LiH & 213 & 1,411 & 610 & 5,054 & 4,560\\
\bh & 32 & 295 & 193 & 669 & 563\\
\bottomrule
\end{tabular}
\end{center}
{\small\textbf{\tabno{readers} Reader audit.} The third numerical column counts words available in only one setting. All 123,964 triples matched, with zero missing or extraneous readers, sign errors or mask errors. Every word is covered, so $P$ is onto and the last column equals the reader count minus $\mathrm{rank}(A)$ for each operator. Of each nullity, readers minus words (91,208, 7,503, 3,643 and 374) is redistribution within words that $Pw=c$ already allows. Sector equality adds words minus $\mathrm{rank}(A)$: 11,979, 2,111, 917 and 189, or 12\%, 22\%, 20\% and 34\% of the nullity.}\par

We found $\mathcal R_g=\mathcal D_g$ in every setting. Thus $\kappa_{\rm read}=1$ for unit weights and for actual shot counts, even word by word. This exhausts the target parities available in the recorded bases. It leaves open the use of off-list observables as control variates, different estimators and new measurement circuits.

\smallhead{What can still change?}
If $w_0$ is feasible, so is $w_0+z$ for $z\in\ker(AP)$. Its calibration response changes by $U^\top z$. Exact cancellation requires $-U^\top w_0$ to lie in $U^\top\ker(AP)$. A large nullity alone says little about the counting cost of approaching that point. Section 8.1 tests the attainable reduction at fixed shot counts and checks what remains under preparation loss.

\newpage
\head{3\quad Calibration under a hidden readout graph}
\textbf{Assignment.} Let $B_{yx}$ be the probability of reported string $y$ conditional on preparing the string $x$. For an ideal score vector $f$, the corrected score $t$ satisfies $B^\top t=f$. For bit $i$ with false-positive and false-negative probabilities $a_i,b_i$, set $d_i=1-a_i-b_i$. The single-site score is $t_i(y_i)=(1-2y_i+a_i-b_i)/d_i$.

For a disjoint pair with input-independent excess double flips $\epsilon$, its joint channel equals the product matrix plus $\epsilon uu^\top$, $u=(1,-1,-1,1)^\top$. For the singleton-corrected product $t_i\otimes t_j$, the expectation equals the ideal parity times $1+4\epsilon/(d_i d_j)$ since $t_i(0)-t_i(1)=2/d_i$. Raw parity can contain lower-order terms under asymmetric noise. Two uniform input registers cannot identify arbitrary input-dependent departures.

\textbf{Mixed registers.} We spread 320,000 assignment shots over all binary strings, weighting each intended input equally. Each family hides a new random permutation with two three-site chains and remaining pairs. For every edge we increase the double-flip and no-flip probabilities by $(0.0004,0.0012,0.0016,0.0020)$ for inputs $(00,01,10,11)$, respectively, subtracting the same amount from each single flip. In a triple each edge perturbation is multiplied by the third site's marginal and both are added to the product channel.

The learner examines all 28 or 45 pairwise flip covariances relative to intended bits. It joins components in descending order above 0.00052, capped at three sites, then estimates every local column by marginalization. Tensor-product dual inversion gives the score without constructing a global inverse. This uses the locality assumption of correlated quantum readout error mitigation (QREM)~\cite{clusters}. Geller and Sun use pair correlations to approximate a multiqubit response~\cite{geller}. Here pairs select blocks whose full columns we fit. We benchmark neither continuous-time Markov (CTMP) mitigation through local rates~\cite{ctmp} nor matrix-free (M3) mitigation on observed strings~\cite{m3}.

\textbf{Scaling.} The main comparison uses all $2^n$ inputs. For clusters of size $k$, a sufficient random design uses $O(k\,2^k\log n)$ settings at fixed failure probability~\cite{arrays,clusters}. With $m$ strings the probability of missing any pattern is at most $\binom nk 2^k\exp(-m/2^k)$. This counts settings. Learning each column to a given precision requires repeated samples and control of unmodeled spectator dependence.

\textbf{Gate drift and spectators.} Initial per-location depolarization strengths are 0.001 for one-qubit gates and 0.003 for two-qubit gates, with factors 0.7 or 1.3 away from two anchor locations. The endpoint multiplies all rates by a factor chosen uniformly from $0.8$, $1.0$ and $1.2$. Repeated active contrasts of depth 128 or 64 estimate local log attenuation. A score receives the exponential of its summed attenuation along the backward-propagated Pauli support.

After each logical CZ, a $ZZ$ rotation of random sign couples the even active site to the next spectator around the ring. For $Q=Z_iZ_j$ and $\theta=0.08$ radians, averaging independent signs in $\exp(\pm i\theta Q/2)$ gives
\[
 \rho\longmapsto \cos^2(\theta/2)\rho+\sin^2(\theta/2)Q\rho Q.
\]
This sign average is a stochastic $ZZ$ channel that attenuates an odd-overlap parity by $\cos\theta$ (0.32\%). We simulate it exactly via Clifford propagation. For each parity the propagated two-site error changes the measured sign only on odd overlap. The active-only fits omit this component. Sign control is ideal. A persistent coherent phase could have different effects.

\textbf{Device provenance.} We use asymmetric single-qubit assignment rates from a 2021 IBM Guadalupe snapshot~\cite{ibm}. Synthetic correlations preserve those marginals. HF loses at most one electron with probability 0.001. Each intended calibration one has loss probability $0.001/N_{\mathrm{e}}$, with $N_{\mathrm{e}}$ the HF electron count. This extra stress can compound preparation effects already present in the snapshot. These additive edges fail where a single flip is rarer than its shift, as on the omitted site 6 and many recent devices (Section 10.2). S4 specifies probe circuits, exposure counts and planning derivatives.

\newpage
\head{4\quad Accuracy at a common shot cost}
We compare the learned blocks with singleton inversion, learned blocks without active gate correction, and randomized readout following the TREX principle~\cite{trex}. A uniform mask before measurement and its classical reversal produce the XOR noise law $q(e)=2^{-n}\sum_x B_{x\oplus e,x}$. Each parity is divided by the associated Walsh coefficient of $q$, estimated from the mixed calibration. We average ideal masks before multinomial sampling. Zero error on the mask $X$ gates favors this arm (S3). The masked method uses its own endpoint draws. The other methods rescore identical histograms.

\begin{center}
\includegraphics[width=.86\linewidth]{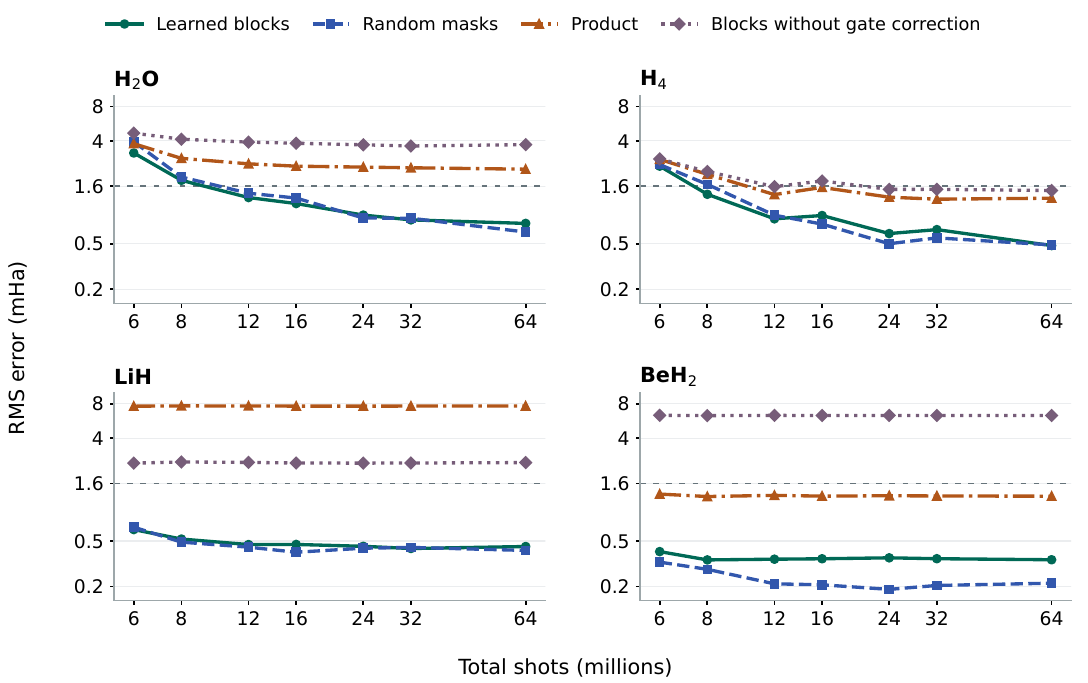}
\end{center}
{\small\textbf{\fignum{curves}} Held-out error relative to each bank root over 40 families at each budget. Both axes are logarithmic. The horizontal reference marks 1.6 mHa. Segments connect sampled budgets. Rates, calibrations and directions are shared across budgets within a family. Only endpoint shots grow with the budget, so flat curves mark a calibration or loss floor (Section 8).}\par

\begin{center}\small
\setlength{\tabcolsep}{5pt}\begin{tabular}{lrrrrrcccc}
\toprule
Bank & Blocks & Masks & Product & No gate & Within 1.6 & B & M & P & N \\
\midrule
H$_2$O & 1.128 & 1.260 & 2.400 & 3.815 & 32 & 12 & 12 & --- & --- \\
H$_4$ & 0.886 & 0.745 & 1.562 & 1.780 & 37 & 8 & 12 & 12 & 12 \\
LiH & 0.466 & 0.399 & 7.635 & 2.417 & 40 & 6 & 6 & --- & --- \\
BeH$_2$ & 0.349 & 0.206 & 1.238 & 6.318 & 40 & 6 & 6 & 6 & --- \\
\bottomrule
\end{tabular}

\end{center}
{\small\textbf{\tabno{costs}} RMS errors in mHa at 16M. Within 1.6 counts learned-block errors of at most 1.6 mHa in 40 trials. B, M, P and N give the first tested cost (millions of shots) meeting the RMS threshold for blocks, masks, product and no gate correction, respectively. A dash means no crossing up to 64M. Masks have ideal $X$ gates here. With 0.1\% gate omission, tested only on \bh, they lose their advantage (S3).}\par

Each budget pays 3.92M pilot shots, 320k assignment, 80k early probes and 60k per qubit for refresh. At 16M this leaves 11.08M endpoint shots on water and 11.20M on the other banks. We rescale the 16M endpoint allocation at other budgets. Even 6M allows more than one million endpoint shots. The crossings describe this policy, not an optimized allocation.

The first crossing measures chemical-accuracy-level RMSE relative to the frozen bank root. It gives no per-run guarantee. For instance, 32 of 40 water estimates met the target at 16M. A crossing can reverse, as for \hf{} without gate correction at 16M.

\newpage
\head{5\quad Which errors survive calibration?}
\begin{center}\small
\begin{tabular}{lrrrr}
\toprule
Bank & $\Delta\,\mathrm{MSE}$ & 95\% interval & ZZ off & Marginal only \\
\midrule
H$_2$O & $-0.317$ & $[-1.375, 0.657]$ & 0.936 & 1.047 \\
H$_4$ & $+0.230$ & $[-0.153, 0.617]$ & 0.769 & 0.901 \\
LiH & $+0.059$ & $[-0.062, 0.189]$ & 0.459 & 0.215 \\
BeH$_2$ & $+0.079$ & $[0.032, 0.134]$ & 0.340 & 0.284 \\
\bottomrule
\end{tabular}

\end{center}
{\small\textbf{\tabno{contrasts}} Learned minus randomized mean squared error at 16M (mHa$^2$). Exploratory percentile intervals resample the 40 paired families 10,000 times. Final columns show learned RMS (mHa) with the indicated endpoint stress removed. Marginal only removes both added correlations and ZZ.}\par

All 160 held-out graphs were recovered exactly. The synthetic edges were therefore easy to separate at this calibration budget. Learned inversion reduced mean squared error against independent inversion on every bank. The paired differences against randomized masks straddled zero on three banks. On \bh{} the randomized method had smaller error. These intervals are pointwise and unadjusted. In the marginal-only diagnostic we replace the endpoint assignment fit with a fresh register while holding the stressed pilot and plan fixed. This diagnostic is outside the cost comparison.

\smallhead{Propagating the shared calibration covariance}
A single assignment register supplies both local inverses and gate contrasts. Two settings sensitive to the same calibration error may reinforce or cancel one another. Treating their calibrations as independent discards both effects. This comparison was added after the registered experiment, with all point estimates and families fixed.

For a fixed graph, direction and allocation, let $\eta\in\mathbb R^p$ collect calibration frequencies, with covariance $\Sigma_\eta\in\mathbb R^{p\times p}$. The linearized variance of the ratio uses the endpoint covariance $V_{\rm shot}$ of $(\widehat R,\widehat D)$ and the summed sensitivity
\[
 g=(1/\widehat D,-\widehat R/\widehat D^2)^\top,\quad
 J=\sum_j [\nabla_\eta \widehat R_j,\nabla_\eta\widehat D_j]\in\mathbb R^{p\times2},\quad
 \widehat V=g^\top [V_{\rm shot}+J^\top\widehat\Sigma_\eta J]g .
\]
For each component $B$, differentiate $B^\top t=f$ to obtain
$\mathrm dt=B^{-\top}(\mathrm df-(\mathrm dB)^\top t)$.
The first term includes the gate factors, whose readout contrasts use the same assignment shots. For random masks, we differentiate each reciprocal Walsh attenuation. Summing sensitivities before projecting retains cross-setting and cross-parameter terms.

For each calibration string $x$, let $p_x$ be the observed register frequencies from $N_x$ shots. Write $h_{xy}$ for the derivative of the energy with respect to $p_x(y)$, including all paths through the inverse and gate fits. The assignment contribution is
\[
 V_{\rm reg}=\sum_x\frac{1}{N_x}\sum_y p_x(y)
 \left[h_{xy}-\sum_z p_x(z)h_{xz}\right]^2 .
\]
Independent refresh frequencies $u_l$ contribute
$\sum_l(\partial\widehat E/\partial u_l)^2u_l(1-u_l)/M_l$, with $M_l=20{,}000$ per branch for the original policy.
This is a fixed-plan approximation: for a fixed target and graph, differentiating $APw=Ac$ gives $AP\,\mathrm{d}w=0$, so under ideal calibration correction the mean reader vector lies in $\mathrm{row}(AP)$ and its inner product with $\mathrm{d}w$ vanishes; under misspecification or preparation loss that cancellation can fail. S6.1 tests sensitivity to calibration reuse, while graph selection and the pilot remain additional sources of uncertainty. Constructing $\widehat E\pm1.96\sqrt{\widehat V}$ uses observed frequencies alone; scoring the interval requires a reference energy. We compare it with the same construction using $V_{\rm shot}$ alone.

\newpage
\head{6\quad Does covariance restore coverage?}
At each fixed bank, method and budget, split conformal prediction instead uses the 38th smallest of 39 independent absolute calibration errors as the radius $q$. Exchangeability alone supports the marginal rank guarantee: the inclusive rule yields at least 95\% marginal coverage for $\widehat E\pm q$ and can be conservative with ties~\cite{conformal}. This oracle benchmark needs 39 known-root trials per bank and method, costing 624M simulated shots at 16M before reuse. Covariance needs no labels or extra shots. The 40 test families share one calibration set, so their split hits are not independent. For independent, identically distributed continuous absolute errors with CDF $F$, the conditional coverage after observing the calibration set is $F(q)$. Across repeated calibration sets, $F(q)$ follows $\mathrm{Beta}(38,2)$, with mean 0.95 and standard deviation 0.034. Conditional on that set, the number of hits among 40 independent test families follows $\mathrm{Binomial}(40,F(q))$.

\begin{center}\small
\begin{tabular}{lrrrrrrr}
\toprule
Bank & Shot & Width & Cov. & Width & Split & Width & Cov. CI (\%) \\
\midrule
H$_2$O & 37 & 3.792 & 37 & 3.872 & 37 & 4.227 & 79.6--98.4 \\
H$_4$ & 35 & 2.887 & 35 & 2.951 & 37 & 3.330 & 73.2--95.8 \\
LiH & 19 & 0.517 & 39 & 2.311 & 38 & 2.108 & 86.8--99.9 \\
BeH$_2$ & 10 & 0.235 & 32 & 0.929 & 39 & 1.442 & 64.4--90.9 \\
\bottomrule
\end{tabular}

\end{center}
{\small\textbf{\tabno{coverage}} Learned-block coverage counts out of 40 and mean full widths in mHa at 16M. Each width follows its count. Cov.\ includes assignment and gate covariance. Split denotes conformal calibration. The last column gives pointwise 95\% Clopper--Pearson bounds for covariance coverage.}\par

\begin{center}
\includegraphics[width=.84\linewidth]{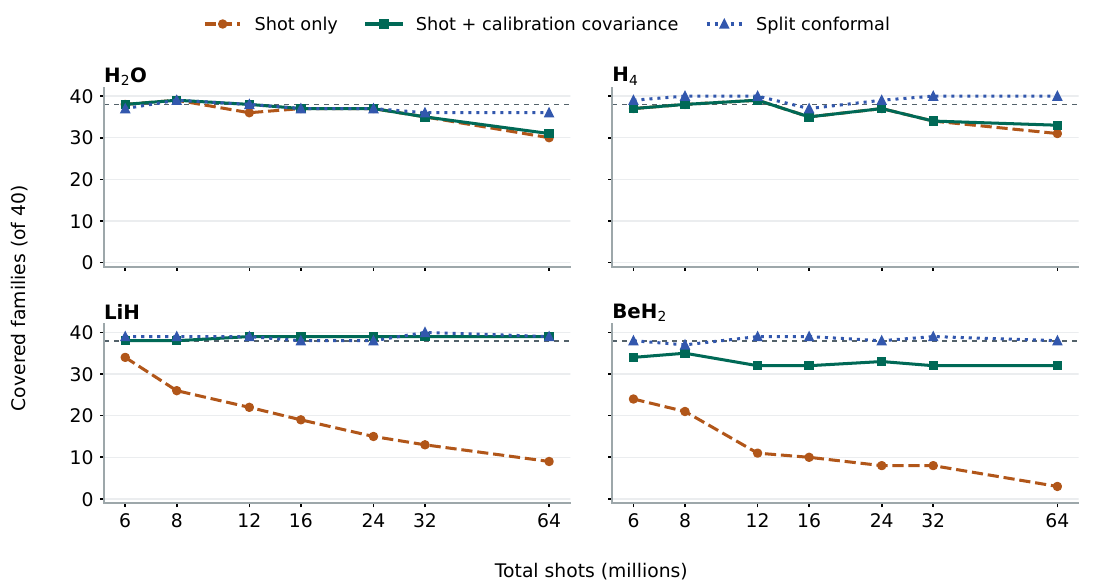}
\end{center}
{\small\textbf{\fignum{intervals}} Coverage across budgets for learned blocks. The dashed reference is 38 out of 40. Curves share families across budgets. A point on the reference line is compatible with a range of population coverages.}\par

On LiH, assignment fluctuations dominate at 16M. The root mean square of the assignment SE is 0.591 mHa versus 0.132 for counting noise. Covariance restores 39 hits, with slightly wider intervals than split conformal. On \bh{}, covariance recovers 22 hits yet leaves eight misses. The observed $+0.235$ mHa mean signed error is comparable to its 0.227 mHa assignment SE.

\textbf{Which quantity is covered?} The independent endpoint estimates $E(v)$ for the selected $v$. The eigensolver targets $E_*$. The pilot and endpoint share assignment data, so independent endpoint shots do not imply independent selection and calibration errors. We score the same intervals twice in Section 7. Since $E(v)\ge E_*$, an upper limit above $E(v)$ also lies above $E_*$, so the upper limit is a valid one-sided bound on $E_*$ whenever it covers $E(v)$. Only the lower limit would need an allowance for selection error, which we do not estimate.

\newpage
\head{7\quad Selection and endpoint error}
For an admissible direction with $v^\dagger Sv>0$, the variational principle gives $E(v)-E_*\ge0$. The signed endpoint error is the archived total error minus this selection term. The following diagnostic uses noiseless projected matrices only for scoring.
\begin{center}\small
\begin{tabular}{lrrrrrrr}
\toprule
Bank & 6M & 8M & 12M & 16M & 24M & 32M & 64M \\
\midrule
H$_2$O & 38/38 & 39/40 & 38/38 & 37/37 & 37/36 & 35/38 & 31/38 \\
H$_4$ & 37/37 & 38/38 & 39/40 & 35/37 & 37/38 & 34/35 & 33/36 \\
LiH & 38/38 & 38/38 & 39/40 & 39/39 & 39/39 & 39/39 & 39/39 \\
BeH$_2$ & 34/34 & 35/35 & 32/32 & 32/32 & 33/33 & 32/32 & 32/32 \\
\bottomrule
\end{tabular}

\end{center}
{\small\textbf{\tabno{targets} Paired coverage.} Each cell counts bank roots / selected energies inside the learned-block covariance interval, out of the same 40 families. M denotes millions of total shots.}\par

At 64M, mean selection and endpoint errors in mHa are $0.317,+0.170$ on \water, $0.151,+0.172$ on \hf, $0.064,-0.025$ on LiH and $0.005,+0.226$ on \bh. On water the net difference is seven trials. At 24M the order reverses (37/36) because negative endpoint error can cancel positive selection error and cover $E_*$ while missing $E(v)$. On \hf{} it is three, with residual endpoint bias still visible. On \bh{} changing targets has almost no effect.
\begin{center}
\includegraphics[width=.96\linewidth]{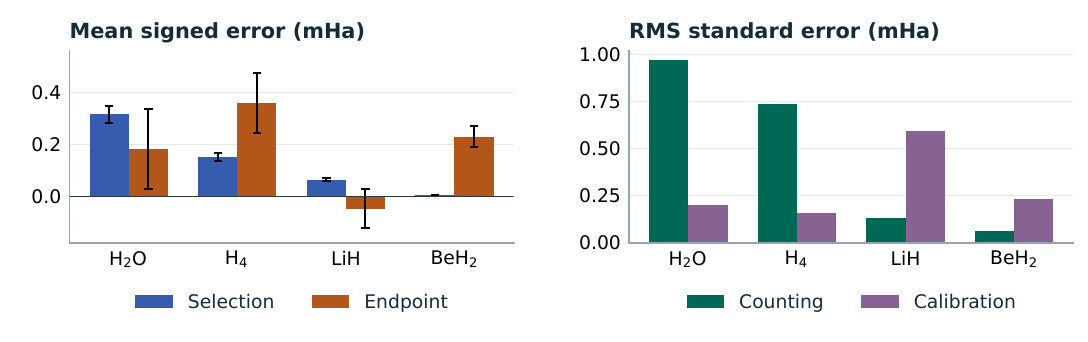}
\end{center}
{\small\textbf{\fignum{components}} Learned blocks at 16M. Left, sample means with one standard error. Right, square roots of mean variance estimates. Calibration includes assignment and refresh. These quantities do not add to the total mean squared error.}\par

\smallhead{What shifts the \bh{} energy?}
At 16M, the squared mean error accounts for 45\% of observed MSE. Replacing the direction by the exact Ritz vector and refitting scores on the same counts changes the mean from $+0.235$ to $+0.230$ mHa. Replacing endpoint histograms by their expectations with the original fit gives $+0.234$ mHa. Removing endpoint loss alone then gives $-0.044$ mHa. The paired loss effect of $+0.279$ mHa is partly offset by preparation errors absorbed into assignment calibration.

With exact assignment and active gate corrections the expected shift is $+0.283$ mHa. Including exact spectator attenuation changes it by less than $0.001$ mHa. Removing endpoint loss as well leaves $+0.005$ mHa from selection. These conditional interventions identify a mechanism in this simulation. They do not estimate an unknown hardware leakage rate.

\newpage
\head{7.1\quad Which constraint suppresses loss bias?}
The bound in Section 2 controls how much a change of coefficients alters an expectation. The measured energy depends on the full implemented operators, including their identity terms. To quantify that difference, fix the fit and plan. Write $R,D$ for the clean endpoint means, $r_\perp,d_\perp$ for their means on the leaked state and $\omega=R/D$. For a classical mixture with leaked fraction $p$ and positive denominators, direct subtraction gives
\[
 \Delta_{\rm loss}=
 \frac{(1-p)R+p r_\perp}{(1-p)D+p d_\perp}-\omega
 =\frac{p(r_\perp-\omega d_\perp)}{(1-p)D+p d_\perp}.
\]
With ideal correction $\omega=E(v)-s$. With fitted corrections we use the actual clean ratio, so residual calibration error stays in the baseline. Zeroing only $r_\perp$ leaves a term proportional to $\omega d_\perp$. Zeroing both diagonals on every modeled determinant suffices for cancellation for any mixture over those determinants under ideal correction.

\smallhead{An eight-qubit test}
Let $L$ evaluate the nonidentity Pauli expansion on the four single-loss determinants of \bh. If $b_j$ is the identity coefficient of operator $j\in\{R,D\}$, the full diagonals are $z_j=LPw_j+b_j\mathbf 1$. The target-matching penalty in S3 uses $\lambda\|L(Pw_j-c_j)\|^2$ with $\lambda=0.001^2/4$. A second penalty uses $\lambda\|z_R\|^2$ for the residual and retains target matching for $D$. We also test this second choice with both penalties multiplied by 100. Finally, we impose $z_R=z_D=0$ as equality constraints without a penalty. Four rows raise the rank of each constraint system from 106 to 110.

\begin{center}\small
\begin{tabular}{lrrr}
\toprule
Plan & Loss shift & Total signed error & Counting SD\\\midrule
Shared (Section 2) & $+0.2787$ & $+0.2344$ & 0.0600\\
Block covariance & $+0.2770$ & $+0.2338$ & 0.0595\\
Target matching & $+0.4083$ & $+0.3528$ & 0.0538\\
Zero residual penalty & $+0.0440$ & $+0.0094$ & 0.0839\\
Zero residual penalty, $100\times$ & $-0.0003$ & $-0.0327$ & 0.0899\\
Both diagonals constrained & $-0.0002$ & $-0.0327$ & 0.0900\\
\bottomrule
\end{tabular}
\end{center}
{\small\textbf{\tabno{loss} Loss interventions.} Families 343--382 at 16M with learned blocks. Entries in mHa give mean $\Delta_{\rm loss}$, mean $\bar E-E_*$ and the square root of mean counting variance. All plans after the first use fitted block counting covariance and the original calibration penalty. Each plan refits weights and allocation before the loss comparison.}\par

\textbf{Independent check.} On families 900--939 the hard constraints reduced the mean loss shift from $+0.2777$ to $-0.00004$ mHa. Counting SD rose from 0.0612 to 0.0917 mHa and the remaining mean total error was $+0.0732$ mHa. Sampled RMSE fell from 0.343 to 0.314 mHa, with paired 95\% interval $[-0.053,+0.016]$ mHa$^2$ for the MSE change. The evidence supports suppression of this loss mechanism. Overall improvement remains uncertain. Other leaked states and coherent cross terms require separate controls.

\newpage
\head{8\quad When calibration limits accuracy}
At 16M on LiH, assignment variance is roughly 20 times counting variance. If these terms are $c/N_c$ and $a/N_{\rm end}$, minimizing their sum at fixed $N_c+N_{\rm end}$ gives $N_c/N_{\rm end}=\sqrt{c/a}$. The coefficient ratio here is approximately $20(0.32/11.20)=0.57$. The observed variance ratio alone would drastically overallocate calibration shots.

\textbf{Joint allocation.} As an exploratory model for a fixed bank, we minimize
\[
  \frac{u}{P^2}+\frac{a}{N_{\rm end}}+\frac{c}{N_c}+\frac{h}{N_g},
  \qquad P+N_{\rm end}+N_c+N_g=15.92\mathrm{M}.
\]
Here $P$ is the pilot budget, $N_{\rm end}$ the endpoint count, $N_c$ assignment shots and $N_g$ gate refresh shots. Early probes cost 80k. We estimate $u$ from mean squared selection error times $P^2$ and each remaining coefficient from mean component variance times its shot count on families 304--342 at 16M. With fixed rank, well-conditioned $S$ and an isolated lowest root, $O_p(P^{-1/2})$ matrix noise gives direction error of the same order. Stationarity of the Rayleigh quotient makes the selection error quadratic, hence $O_p(P^{-1})$. Its square motivates $u/P^2$ given bounded scaled moments. Near degeneracy, rank changes or a calibration floor can invalidate this model. It omits bias and interactions. We fit $u$ at 3.92M. S8 checks the extrapolation to 1.18M on \bh{} separately.
\begin{center}
\includegraphics[width=.97\linewidth]{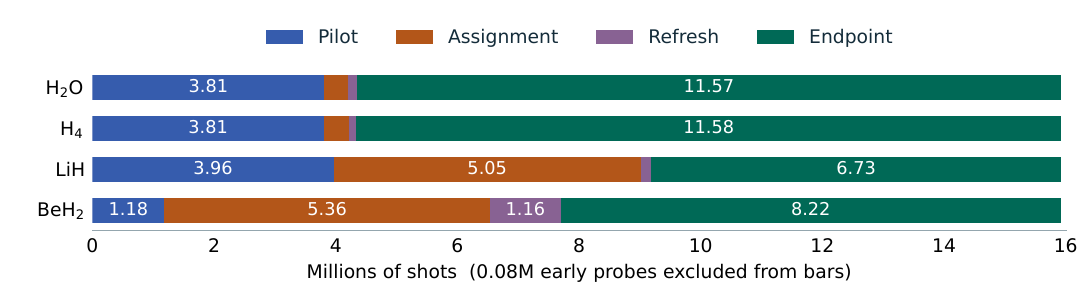}
\end{center}
{\small\textbf{\fignum{budgets}} Model-based allocations in millions of shots. We apply floors on each resource and round to feasible counts (S2). A minimum of 5,000 shots per refresh branch binds for water and \hf. Unlabeled segments are assignment 0.39M and refresh 0.15M for water, 0.41M and 0.12M for \hf, and refresh 0.17M for LiH.}\par

\textbf{Fresh validation.} For each bank, 40 new families compare the original 16M design with the proposed allocation. Paired percentile intervals resample families 10,000 times. These exploratory intervals are pointwise.
\begin{center}\small
\begin{tabular}{lrrrr}\toprule
Bank & Original RMSE & Rescaled RMSE & $\Delta\mathrm{MSE}$ & 95\% interval\\\midrule
\water & 1.248 & 0.994 & $-0.568$ & $[-1.429,0.276]$\\
\hf & 0.791 & 0.813 & $+0.035$ & $[-0.339,0.397]$\\
LiH & 0.740 & 0.400 & $-0.388$ & $[-0.726,-0.135]$\\
\bh & 0.314 & 0.215 & $-0.052$ & $[-0.086,-0.022]$\\\bottomrule
\end{tabular}
\end{center}
{\small\textbf{\tabno{allocation}} Original and rescaled allocations on families 500--539 at 16M. RMSE in mHa, MSE in mHa$^2$.}\par

Table~\ref{tab:allocation} retains the first validation. Both arms pay 16M. The second fits weights assuming the original calibration costs and then rescales setting counts to the paid budget. Refitting at the paid count gives RMSEs of 0.803, 0.823, 0.402 and 0.189 mHa in table order (S5). LiH and \bh{} improve in both analyses. The apparent water gain disappears after averaging over endpoint draws. Predicted RMSE is 1.0817 mHa for Original and 1.0823 for the refit (S5.1). The LiH baseline changes to 0.572 mHa with the registered draw order on the same keys.

\newpage
\head{8.1\quad How much can the same records buy?}
On families 343--382 at 16M we change only the coefficients. Off uses corrected counting covariance. On adds the shared penalty from learned blocks and refreshed gates. Both solve once per operator at the paid counts with the same ridge rule, justified to first order by Section~2's linear-in-$b$ property whenever the planning and constraint matrices coincide. Original uses the early model (S4).

\textbf{What survives a finite pilot?}
We estimate counting covariance and calibration derivatives from the pooled 3.92M pilot. Two simulation benchmarks substitute the exact pilot law before drift or endpoint law after drift, keeping the same calibration and direction.

\begin{center}\small
\setlength{\tabcolsep}{5pt}
\begin{tabular}{lrrrrrr}
\toprule
 & \multicolumn{2}{c}{Calibration alone} & \multicolumn{4}{c}{Counting plus calibration}\\
\cmidrule(lr){2-3}\cmidrule(lr){4-7}
Bank & Off & On & Off & On & Pilot law & Endpoint law\\
\midrule
\water & 0.1170 & 0.0229 & 1.0862 & 0.9911 & 0.9240 & 0.9240\\
\hf & 0.0659 & 0.0158 & 0.5966 & 0.5462 & 0.5437 & 0.5437\\
LiH & 0.4656 & 0.0302 & 0.4796 & 0.0496 & 0.0493 & 0.0493\\
\bh & 0.0740 & 0.0220 & 0.0764 & 0.0268 & 0.0268 & 0.0268\\
\bottomrule

\end{tabular}
\end{center}
{\small\textbf{\tabno{sensitivity} Sensitivity to calibration.} Mean first-order variances in mHa$^2$ under the noisy endpoint law, excluding bias and selection. Off and On use the finite pilot. The exact laws use coupling.}\par

Relative to the same finite uncoupled baseline, the coupled pilot retains 58.66\%, 95.18\%, 99.93\% and 99.99\% of the endpoint-law reduction in combined variance, in table order. We divide the Off-to-On difference by the Off-to-endpoint-law difference. This contrast includes drift as well as finite-pilot estimation. On water the exact pilot and endpoint columns agree to four decimals. The main cost there comes from estimating moments.

\textbf{Does lower variance improve energy estimates?}
On \bh, coupling alone raises predicted RMSE from 0.334 to 0.343 mHa despite a large drop in calibration variance. Removing endpoint loss alone reverses the comparison (0.298 to 0.188). The loss shift and other signed errors partly cancel in the uncoupled plan. Zeroing each loss diagonal raises the rank for each operator from 4,832 to 4,838 on water, 608 to 612 on \hf, 494 to 498 on LiH and 106 to 110 on \bh.
\begin{center}\small
\begin{tabular}{lrrrrr}
\toprule
Bank & Original & Off & On & On with constraints & Loss shift\\
\midrule
\water & 1.119 & 1.194 & 1.142 & 1.087 & $-0.00020$\\
\hf & 0.834 & 0.860 & 0.821 & 0.774 & $+0.00001$\\
LiH & 0.457 & 0.643 & 0.439 & 0.309 & $-0.00139$\\
\bh & 0.346 & 0.334 & 0.343 & 0.223 & $-0.00021$\\
\bottomrule

\end{tabular}
\end{center}
{\small\textbf{\tabno{prediction} Prediction at fixed counts.} Predicted bank-root RMSE (Section 2.1) and mean signed loss shift under the constrained plan, in mHa. S6 reports paired 95\% intervals for both predicted and sampled MSE.}\par

\textbf{Why combine the two steps?} Reducing calibration sensitivity without controlling preparation loss can make intervals sharply overconfident. Table~\ref{tab:fourway} isolates all four combinations on 40 fresh \bh{} families (1200--1239) at 16M shots, holding pilot moments, setting counts, calibration and endpoint histograms identical across fits (S6.1 gives all three eight-qubit banks and calibration-reuse controls).
\begin{center}\small
\setlength{\tabcolsep}{6pt}
\begin{tabular}{lrrrr}
\toprule
Fixed-count \bh{} fit (1200--1239) & Loss shift & Sampled RMSE & Mean width & Root hits\\
\midrule
Neither intervention (Off) & $+0.251$ & 0.333 & 1.086 & 36/40\\
Calibration penalty only (On) & $+0.286$ & 0.332 & 0.652 & 22/40\\
Loss constraints only (Loss) & $-0.0001$ & 0.327 & 1.429 & 37/40\\
Both interventions (Both) & $-0.0001$ & 0.192 & 0.846 & 38/40\\
\bottomrule
\end{tabular}
\end{center}
{\small\textbf{\tabno{fourway} Controlled \bh{} four-way ablation (fresh families 1200--1239).} Mean population loss shift, sampled bank-root RMSE and mean full covariance interval width in mHa; root hits out of 40. The original early-model plan on the same cohort gives RMSE 0.301 mHa, width 0.964 mHa and 35/40 hits.}\par

Penalizing calibration sensitivity alone narrows the mean interval from 1.086 to 0.652 mHa while leaving a $+0.286$ mHa loss shift in place; coverage collapses from 36/40 to 22/40. Adding the loss constraints removes the shift ($-0.0001$ mHa), after which the calibration penalty reduces calibration variance by 70\% (from 0.1303 to 0.0390 mHa$^2$), lowers sampled RMSE to 0.192 mHa and raises coverage to 38/40 (exact 95\% binomial interval 83.1\%--99.4\%, so observed recovery does not establish nominal 95\% coverage). The sampled MSE interaction, $\mathrm{Both}-\mathrm{Loss}-\mathrm{On}+\mathrm{Off}$, is $-0.069$ mHa$^2$ with a paired 95\% interval of $[-0.107,-0.033]$ mHa$^2$ (10,000 resamples; this interaction depends on the MSE scale and the modeled loss support). Relative to the original plan, paired sampled $\Delta\mathrm{MSE}$ intervals confirm reductions on fresh LiH ($0.729\to0.254$ mHa, $[-0.863,-0.196]$ mHa$^2$) and \bh{} ($0.301\to0.192$ mHa, $[-0.087,-0.023]$ mHa$^2$), whereas fresh \hf{} ($0.736\to0.694$ mHa, $[-0.176,+0.054]$ mHa$^2$) and initial water ($1.128\to1.123$ mHa, $[-0.312,+0.284]$ mHa$^2$) remain statistically unresolved despite negative predicted-MSE intervals (S6).

\newpage
\head{9\quad Two \bh{} runs on IBM Kingston}
We ran the 32 settings of the eight-qubit \bh{} bank on IBM Kingston~\cite{kingston} as an exploratory hardware demonstration. The 295 target words and the bank root were fixed before execution, and each layout mapped the four logical pairs to native edges without SWAPs. We calibrated readout with 32 input strings, estimated gate attenuation, selected a direction from a uniform pilot and collected separate unmasked and randomized (TREX) endpoints. As in the simulations, every circuit prepared only the HF bit string, so the runs test readout and measurement corrections rather than state preparation (Section~10). Neither run tested the constrained refit of Section~8.1.
\begin{center}\footnotesize
\setlength{\tabcolsep}{3.2pt}
\begin{tabular}{llrrrrrrc}
\toprule
Epoch / fit & Arm & Err.\ root & Err.\ sel. & Shot SE & Cal.\ SE & Total SE & $\widehat D$ & \shortstack{$E_*$ in\\$\pm1.96$ SE}\\
\midrule
Epoch 1 (adjacent) & Raw & $+13.845$ & $+13.765$ & 0.164 & 0.000 & 0.164 & 1.000 & No\\
 & No gate & $+7.390$ & $+7.310$ & 0.167 & 0.149 & 0.224 & 1.000 & No\\
Single depth & Product / learned & $+5.969$ & $+5.890$ & 0.168 & 0.149 & 0.224 & 1.000 & No\\
 & Randomized (TREX) & $+3.325$ & $+3.246$ & 0.207 & 0.193 & 0.283 & 0.999 & No\\
\addlinespace
Epoch 2 (disjoint) & Raw & $+10.859$ & $+10.751$ & 0.173 & 0.000 & 0.173 & 1.001 & No\\
 & No gate & $+2.044$ & $+1.936$ & 0.175 & 0.218 & 0.279 & 1.001 & No\\
Single depth & Product / learned & $+0.962$ & $+0.854$ & 0.176 & 0.218 & 0.280 & 1.001 & No\\
 & Randomized (TREX) & $+1.208$ & $+1.100$ & 0.220 & 0.209 & 0.303 & 1.000 & No\\
Depth one & Product / learned & $-0.405$ & $-0.513$ & 0.177 & 0.237 & 0.296 & 1.001 & Yes\\
 & Randomized (TREX) & $-0.165$ & $-0.273$ & 0.221 & 0.228 & 0.318 & 1.000 & Yes\\
\bottomrule

\end{tabular}
\end{center}
{\small\textbf{\tabno{kingston} Signed errors and conditional standard errors (mHa).} Errors refer to $E_*=-15.566208$ Ha and $E(v)$. Single depth uses the depth-64 probes. Depth one extrapolates from depths 2 and 64. Selection contributed $+0.079$ and $+0.108$ mHa. The last column checks only whether $E_*$ lies within 1.96 conditional total SEs; these SEs condition on realized randomizations and omit drift and model error (Epoch~1's product error spans about 27 SEs, and TREX's omitted mask variation is comparable to the SE; S7.1).}\par

\noindent\begin{minipage}{\linewidth}
\begin{center}
\includegraphics[width=.96\linewidth]{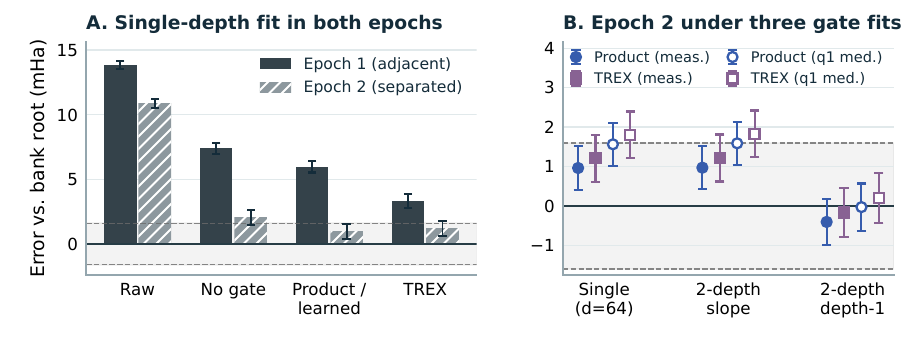}
\end{center}
{\small\textbf{\fignum{kingston}} Errors relative to $E_*$ with conditional $1.96$ SE bars (Panel A uses the same single-depth correction for both epochs, with shading $\pm1.6$ mHa). The last two rows of Table~\ref{tab:kingston} use the archived depth-one fit. Panel B rescores identical Epoch~2 histograms under three probe fits; open markers replace physical qubit 149's anomalous single-qubit rate by the remaining median.}\par
\end{minipage}\par

\newpage
\textbf{Epoch designs and readout learner.} Epoch~1 used adjacent pairs, a single probe depth and a pause between pilot and endpoints. Epoch~2 used separated pairs, an uninterrupted batch and two probe depths with the opposite target orientation. The archived configuration records the depth-one extrapolation of S7.1 for Epoch~2. We cannot verify when this choice was made relative to inspecting outcomes. The largest positive pair covariances ($5.0\times10^{-5}$ and $6.7\times10^{-5}$) lay 1.5 and 2.2 SEs from zero, while the 0.00052 threshold sat 26 and 33 median SEs above zero. Both runs therefore learned singleton blocks and equal product inversion by construction, so they do not test the learned graph.

\textbf{Common correction.} Applying the depth-64 single-depth correction to each epoch at its own original pilot weights gives product errors of $+5.969\pm0.224$ and $+0.962\pm0.280$ mHa, and TREX errors of $+3.325\pm0.283$ and $+1.208\pm0.303$ mHa (one conditional SE). All four intervals miss the root. Using unrounded values, the Epoch~2 product error is 3.43 SEs. The two positive interval checks in Table~\ref{tab:kingston} depend on the choice of fit.

\textbf{What the comparison isolates.} The cleanest contrast lies within Epoch~2 itself: changing only the gate correction at fixed Epoch~2 weights and counts moves the product error from $+0.962$ mHa (single-depth) to $-0.405$ mHa (depth-one, Table~\ref{tab:kingablation}). On the pair holding physical qubit 149 that correction was negative and clipped to zero; replacing its anomalous single-qubit rate by the median of the other seven moves the product error to $-0.029$ mHa. Across epochs, readout-only root error fell from $+7.390$ to $+2.044$ mHa and single-depth product error from $+5.969$ to $+0.962$ mHa, but layout, timing, calibration, shot counts and probes all changed together, so no single intervention is isolated. Two exploratory runs cannot establish repeatability or interval coverage; future hardware studies should retain individual mask and randomization histograms and repeat a fixed layout across independent epochs.

\newpage
\newpage
\head{10\quad Interpretation and reproducibility}
\smallhead{What the Hartree--Fock reference leaves untested}
Each primary benchmark starts from the same intended determinant $|F\rangle=|1^{N_{\rm e}}0^{n-N_{\rm e}}\rangle$ for its bank. The setting uses local Clifford gates and at most one layer of disjoint CZ gates. The trial superposition enters through classical operator coefficients (S4). Its preparation cost and noise are absent. Ideal reference expectations are classically elementary here. Section~10.3 changes only the endpoint input. Three limits remain.

\textbf{Loss support.} Removing one occupied electron gives just $N_{\rm e}$ possible bit strings. A correlated state can have support after loss on as many as $\binom{n}{N_{\rm e}-1}$ determinants of the $n$ spin orbitals, exponential at fixed filling. Even that many diagonal constraints would miss coherences. One alternative for a pure reference and known annihilation channels is to restrict both operators to zero on the span of the loss images $a_j|\psi_0\rangle$. Its dimension is at most $n$, but finding the images and realizing all block constraints in the available readers may be difficult. Symmetry verification~\cite{symmetry,mcardle} would remove every parity-odd leaked component for any reference, but it needs the fermion parity among the readable parities. In the recorded \bh{} circuits that parity is readable in only 2 of 32 settings, which hold 75 of 669 readers, so this route would need new circuits.

\textbf{Attenuation.} Every word containing $X$ or $Y$ has zero expectation on $|F\rangle$ and on the modeled mixture of loss determinants. Multiplicative gate depolarization or sign-averaged spectator $ZZ$ attenuation preserves these zeros. This limits one source of bias in the small spectator shift on \bh{} (Section 7). It leaves sampling noise and possible mixing by imperfect readout correction. A correlated reference can expose nonzero means on many more words to attenuation.

\textbf{Planning information.} The original planner knows the exact ideal HF law and approximates the noise with fitted rates. Off in Section 8.1 instead estimates moments from the pilot. On water, its predicted RMSE is 1.194 versus 1.119 mHa for Original. Known ideal moments can help, but the penalty and readout model also differ. For a reference with intractable ideal moments the same shortcut is unavailable.

\smallhead{Which families answer which question?}
\begin{center}\small
\setlength{\tabcolsep}{4pt}
\begin{tabular}{@{}lll@{}}
\toprule
Families & Role & Simulation order\\
\midrule
304--342 & Interval calibration and allocation training & Registered\\
343--382 & Primary evaluation and paired analyses & Registered$^{a}$\\
500--539 & Rescaled and refitted allocation (S5) & Validation$^{b}$\\
900--939 & Fresh \bh{} loss test (Section 7.1) & Registered$^{a}$\\
1200--1239 & Fresh eight-qubit reweighting (S6, Section~10.2) & Registered\\
1600--1799 & \bh{} stress tests on both profiles (S8) & Registered order\\
\bottomrule
\end{tabular}
\end{center}
{\small\textbf{\tabno{families} Family cohorts.} The registered order draws assignment before early probes, then refresh and endpoints in increasing budget order. Validation draws early probes first, then assignment and refresh, going directly to 16M. Pilots use separate streams. $^{a}$Section 7.1 redraws endpoints with a common seed per family across plans. $^{b}$S5 also replays the registered order on LiH and \bh. Section~10.2 repeats 304--382 (all four banks) and 1200--1239 (\bh) under 2026 ibm\_boston rates.}\par

\newpage
\head{10.1\quad Calibration limits and transfer}
\textbf{When calibration fails.} Graph recovery was perfect in the primary test. In the conditional \bh{} tests of S3, covariance intervals covered only 16/40 roots at quarter-strength edges and 13--21/40 when chains exceeded the three-site cap. Raising readout rates by 20\% after calibration left all 40 partitions correct but gave zero hits. RMSE rose to 3.760, 4.308 and 6.500 mHa for blocks, product and ideal masks. Masks also depend on the extra gates. A 0.001 omission probability per requested $X$ raised mask RMSE from 0.252 to 0.850 mHa with zero hits. These tests motivate fresh rate checks and explicit mask characterization.

\textbf{Can 32 inputs replace 1,024?} On water we use a strength-three orthogonal array. For each five-bit row $r$ prepare the ten bits $r\cdot j\bmod 2$, $j=16,\ldots,25$. Any three columns are independent over the binary field. Every triple pattern receives $4\times10{,}000=40{,}000$ shots, close to the full design (39,936--40,064 with integer rounding). All 40 graphs were recovered. Sampled RMSE fell from 1.128 to 0.812 mHa, paired $\Delta\mathrm{MSE}=-0.612$ with 95\% interval $[-1.229,-0.056]$ mHa$^2$.

Holding each design's calibration and pilot plan fixed, we integrated over the final endpoint draw as in Section 2.1. The RMS errors of the population ratios were 0.562 and 0.556 mHa and RMS counting SDs were 0.967 and 0.966 mHa. Predicted RMSE was 1.119 versus 1.115 mHa, paired MSE change $-0.010$ $[-0.120,+0.100]$ mHa$^2$. The apparent gain largely disappears after averaging over endpoint noise. This supports feasibility under local channels. It establishes neither superiority nor equivalence. Every planted correlation spans at most three sites, which a strength-three array samples completely by design. We did not run the longer chains or the external bit of S3 with the array.

\textbf{Scaling and transfer.} Local calibration at bounded cluster size, summed sensitivities and square-root allocation can operate on compact representations. Enumerating all outcomes for verification and explicitly building $A$ over growing spin sectors can cost exponentially much. The array reduces input settings only. Conformal coverage is marginal for exchangeable families at a fixed budget. It need not transfer to another processor or survive budget selection. Each coverage count uses 40 families, enough to detect the \bh{} shortfall but not to tell 90\% from 95\% coverage. Section 10.2 repeats the study with one device's 2026 rates.

\begin{center}\small
\begin{tabular}{lrrrrr}
\toprule
Bank & Qubits & Directions & Words & Settings & \shortstack{Bank truncation\\error (mHa)} \\
\midrule
Stretched \water & 10 & 7 & 16{,}811 & 1{,}344 & 0.04381 \\
Stretched \hf & 8 & 7 & 2,719 & 433 & 0.01956 \\
LiH & 8 & 7 & 1,411 & 213 & 0.03223 \\
\bh & 8 & 5 & 295 & 32 & 0.00330 \\
\bottomrule
\end{tabular}
\end{center}
{\small\textbf{\tabno{banks}} Bank root minus exact ground energy in the specified spin sector. These errors depend on classical preselection (S1). They do not bound basis-set or model error.}\par

\textbf{Reproducibility.} \url{https://github.com/gutama/clifford_qc}\\
See \href{https://github.com/gutama/clifford_qc/blob/d5a6f9e2f1d9d9f6c856f4eed7d12b7ce3635974/docs/restart/MIXED_CHANNEL_PROTOCOL.md}{\texttt{docs/restart/MIXED\_CHANNEL\_PROTOCOL.md} (d5a6f9e)}, the \href{\repo/benchmarks/run_mixed_channel.py}{producer}, \record{MIXED_CHANNEL}{family archives} and \href{\repo/REPRODUCING.md}{replay instructions}. Families 304--342 calibrate intervals and 343--382 evaluate them. The covariance analysis and all follow-up comparisons are exploratory. The \href{https://github.com/gutama/clifford_qc/tree/3d65c075303630c5e269996f834fd5d09bfb56b9/paper_calibrated_subspace}{numerical supplement} holds the reader audit, paired reweighting records, the Boston \bh{} four-fit archive (\texttt{boston\_beh2.py}, \texttt{boston\_beh2.json.gz}) and the Kingston offline verifier (\texttt{check\_hardware.py} on \texttt{kingston\_hardware.json.gz}), with pinned SHA-256 digests in the supplement README. S5--S7 report validation, coverage and hardware checks. The \texttt{review\_*.py} scripts generate and verify the S8 records (see the supplement README). Section 10.2's primary records are rebuilt by \href{https://github.com/gutama/clifford_qc/blob/3d65c075303630c5e269996f834fd5d09bfb56b9/benchmarks/run_recent_device.py}{\texttt{run\_recent\_device.py}} and \href{https://github.com/gutama/clifford_qc/blob/3d65c075303630c5e269996f834fd5d09bfb56b9/paper_calibrated_subspace/transfer.py}{\texttt{transfer.py}}.

\newpage
\head{10.2\quad Recent-device readout rates}
We reran families 304--382 on all four banks with the readout marginals of qubits 0--9 of the ibm\_boston snapshot of 17 April 2026~\cite{boston}. Its median false-positive and false-negative rates on these sites are 0.0017 and 0.0056, against 0.0067 and 0.0287 on our Guadalupe sites. Family keys, permutations, drift, gate rates, loss and shot counts are unchanged, so each family pairs with its registered namesake.

\textbf{Capped correlations.} The registered additive edges would make 22.5\% of ordered pair inputs on these sites negative. We cap each edge at half of $\min[p_k(1-p_{k+1}),(1-p_k)p_{k+1}]$ for the intended input. No site joins more than two edges, so every probability stays non-negative. The cap binds on 60\% of pair inputs here and never on the Guadalupe sites, where the largest planted shift is 0.40 of that room. With NumPy 2.5.5 and SciPy 1.18.1 under Python 3.12.13, two replayed registered families each of \bh{} and LiH reproduced their histograms exactly.

\begin{center}\small
\setlength{\tabcolsep}{4.2pt}
\begin{tabular}{l*{11}{c}}
\toprule
 & \multicolumn{2}{c}{Exact graphs} & \multicolumn{2}{c}{Learned RMSE} & Masks & Product & & \multicolumn{4}{c}{Hits for $E_*$}\\
\cmidrule(lr){2-3}\cmidrule(lr){4-5}\cmidrule(lr){9-12}
Bank & G & B & G & B & B & B & B (M) & Cov.\ G & Shot B & Cov.\ B & Split B\\
\midrule
\water & 40 & 37 & 1.128 & 0.923 & 0.732 & 1.719 & 8 & 37 & 36 & 36 & 36\\
\hf & 40 & 37 & 0.886 & 0.798 & 0.506 & 1.116 & 8 & 35 & 34 & 34 & 31\\
LiH & 40 & 36 & 0.466 & 0.478 & 0.210 & 5.556 & 6 & 39 & 11 & 35 & 38\\
\bh & 40 & 37 & 0.349 & 0.364 & 0.180 & 0.818 & 6 & 32 & 1 & 15 & 40\\
\bottomrule

\end{tabular}
\end{center}
{\small\textbf{\tabno{transfer} Guadalupe (G) and ibm\_boston (B) rates.} Held-out families 343--382 at 16M. Graphs and hits are out of 40, RMSE in mHa. B (M) is the first tested budget, in millions of shots, at which learned blocks reach 1.6 mHa. Masks have ideal $X$ gates. Split intervals are trained on families 304--342 under each profile.}\par

No spurious edge was learned. Weakened edges were missed in three or four families per bank, with 237/240, 197/200, 196/200 and 197/200 true edges found. Paired 95\% intervals for the learned-block MSE change include zero on every bank, and water first reached 1.6 mHa at 8M instead of 12M. Masks lower sampled RMSE on all four banks with ideal $X$ gates. Their covariance intervals cover 39, 40, 39 and 28 roots out of 40 in table order under Boston rates, versus 36, 38, 35 and 38 under Guadalupe rates. Even this lower Boston RMSE leaves substantial undercoverage on \bh.

\textbf{Why \bh{} coverage fell to 15/40.} Lower readout error shrank the RMS assignment SE on LiH from 0.591 to 0.414 mHa and on \bh{} from 0.227 to 0.129 mHa, while mean signed error rose from $+0.017$ to $+0.316$ mHa on LiH and from $+0.235$ to $+0.309$ mHa on \bh{} (selection $+0.004$ mHa). All 25 \bh{} misses exceeded $E_*$ by more than 1.96 SEs, with zero misses on the low side. Separating by graph recovery shows 15/37 root hits on exact graphs (22 high misses, mean $+0.273$ mHa, RMS SE 0.136 mHa) and 0/3 on incomplete graphs (mean $+0.750$ mHa, RMS SE 0.112 mHa). Changing the target to $E(v)$ still leaves 15/40 hits overall, ruling out missed edges or direction selection as complete explanations.

\textbf{Testing the four-fit remedy under Boston rates.} To test whether combining calibration reweighting with loss constraints transfers to the Boston profile, we repeated the fixed-count \bh{} four-fit comparison on both the held-out cohort (343--382, replayed from Table~\ref{tab:transfer}) and 40 fresh Boston families (1200--1239), holding each family's pilot, learned graph, calibration, weights within each fit and counts fixed when toggling endpoint loss (\texttt{boston\_beh2.py}).
\begin{center}\footnotesize
\setlength{\tabcolsep}{4.0pt}
\begin{tabular}{llrrrrr}
\toprule
Cohort & Fixed-count \bh{} fit & Loss shift & RMSE & Width & $E_*$ hits (hi,lo) & $E(v)$ hits (hi,lo)\\
\midrule
343--382 & Original (Table~\ref{tab:transfer}) & $+0.3659$ & 0.364 & 0.517 & 15/40 (25,0) & 15/40 (25,0)\\
 & Neither (Off) & $+0.2416$ & 0.222 & 0.592 & 31/40 (9,0) & 31/40 (9,0)\\
 & Penalty only (On) & $+0.3236$ & 0.347 & 0.310 & 2/40 (38,0) & 3/40 (37,0)\\
 & Loss constraints only & $-0.0002$ & 0.205 & 0.743 & 38/40 (1,1) & 38/40 (1,1)\\
 & Both interventions & $-0.0002$ & 0.140 & 0.419 & 36/40 (4,0) & 36/40 (4,0)\\
\addlinespace
1200--1239 & Original & $+0.3646$ & 0.397 & 0.540 & 12/40 (28,0) & 13/40 (27,0)\\
 & Neither (Off) & $+0.2419$ & 0.231 & 0.599 & 33/40 (7,0) & 33/40 (7,0)\\
 & Penalty only (On) & $+0.3215$ & 0.374 & 0.312 & 3/40 (37,0) & 3/40 (37,0)\\
 & Loss constraints only & $-0.0002$ & 0.187 & 0.744 & 37/40 (3,0) & 37/40 (3,0)\\
 & Both interventions & $-0.0001$ & 0.135 & 0.420 & 35/40 (5,0) & 37/40 (3,0)\\
\bottomrule

\end{tabular}
\end{center}
{\small\textbf{\tabno{bostonfourway} \bh{} four-fit comparison under 2026 ibm\_boston rates.} Both cohorts have 40 families (37 exact graphs each) at 16M shots. Population loss shift, sampled RMSE against $E_*$, and mean full covariance width are in mHa; parenthetical counts give misses above and below $\pm1.96$ SE for $E_*$ and $E(v)$.}\par

\textbf{What the refit changes.} Original uses the known HF law with a forward model. Off already changes the moments, readout model and penalty. In the held-out cohort this changes the loss shift from $+0.366$ to $+0.242$ mHa and sampled RMSE from 0.364 to 0.222 mHa. The factorial baseline is Off. Against Off, Both lowers predicted RMSE from 0.220 to 0.140 mHa (fresh 0.239 to 0.137) and sampled RMSE from 0.222 to 0.140 (fresh 0.231 to 0.135). Paired sampled MSE changes in mHa$^2$ are reported for families 343--382 ($-0.030$ $[-0.047,-0.014]$) and 1200--1239 ($-0.035$ $[-0.057,-0.016]$). The sampled interactions are $-0.094$ and $-0.104$ mHa$^2$.

On narrows intervals while leaving a $+0.324$ mHa shift, with just 2/40 hits. Both nearly removes that shift and has 36 hits, two fewer than Loss. The three incomplete graphs in each cohort retain positive mean errors under Both ($+0.298$ and $+0.180$ mHa). The capped perturbations also change between profiles, so this comparison cannot isolate marginal rates alone.

\newpage
\head{10.3\quad How far does loss protection transfer?}
We generated 200 additional \bh{} families per profile (1600--1799, S8). We compare plans at the same pilot, fitted graph, calibration and endpoint counts within each family. For these exploratory contrasts we use predicted RMSE against $E_*$ (Section~2.1) to average over the final draw. Sampled RMSE and root hits retain that draw. The original registered endpoint remains sampled RMSE.

\begin{center}\small
\setlength{\tabcolsep}{5pt}
\begin{tabular}{llrrrrr}
\toprule
Profile & Plan & Loss shift & Predicted & Sampled & Width & Root hits\\
\midrule
Guadalupe & Original & $+0.279$ & 0.345 & 0.343 & 0.933 & 166\\
& Off & $+0.251$ & 0.319 & 0.318 & 1.085 & 184\\
& On & $+0.277$ & 0.327 & 0.327 & 0.642 & 124\\
& Loss & $<0.001$ & 0.363 & 0.362 & 1.436 & 193\\
& Both & $<0.001$ & 0.243 & 0.236 & 0.823 & 185\\
\addlinespace
Boston & Original & $+0.364$ & 0.338 & 0.340 & 0.530 & 100\\
& Off & $+0.243$ & 0.204 & 0.205 & 0.594 & 170\\
& On & $+0.317$ & 0.320 & 0.322 & 0.310 & 24\\
& Loss & $<0.001$ & 0.188 & 0.188 & 0.743 & 194\\
& Both & $<0.001$ & 0.119 & 0.121 & 0.416 & 182\\
\bottomrule
\end{tabular}
\end{center}
{\small\textbf{\tabno{large} Additional 16M-shot simulations.} Mean signed loss shift (absolute value where bounded), predicted and sampled RMSE, and mean full width in mHa. Hits are out of 200 for nominal 95\% covariance intervals.}\par

\textbf{Accuracy and coverage.} The predicted MSE change for Both relative to Off is $-0.043$ $[-0.060,-0.027]$ on Guadalupe and $-0.027$ $[-0.034,-0.021]$ mHa$^2$ on Boston. The combined fit has the smallest RMSE on each profile under the modeled loss. Loss alone gives wider intervals with more hits. On Boston, Both covers 182/200 roots (pointwise 95\% Clopper--Pearson interval 86.2--94.6\%). Relearning the readout graph in a bootstrap raises the count to 183 (S8). These data do not support a general claim of nominal coverage.

\textbf{Why Off changes the loss shift.} Sector equality leaves the ionized diagonals free. On Boston the mean ideal residual diagonal over one-loss states drops from 0.365 Ha for Original to 0.243 Ha for Off. Substitution in the noiseless ratio gives shifts of 0.364 and 0.243 mHa, close to the noisy shifts. On Guadalupe the corresponding diagonals change much less (0.280 to 0.252 Ha). The refit changes several inputs together. It need not reduce loss bias on a different bank.

\textbf{Changing the error.} Tripling the probability of a single loss changes Boston predicted RMSE under Both by less than 0.001 mHa. Replacing the channel by uniform two-electron loss at the original probability raises it to 0.336 mHa. The constraints protect the modeled determinants, with no such guarantee elsewhere (S8.1).

\textbf{Changing the input.} At fixed HF plans, the word-to-sector counting variance ratio falls from 7.27 on a loss-free HF input to 3.01 on an equal superposition of two determinants in the same spin sector (S8.1). This check changes the endpoint state only. It leaves correlated-state planning and preparation costs open.

\newpage
\head{11\quad Conclusion}
Across four classically selected molecular subspaces measured on Hartree--Fock references, relaxing wordwise conservation ($Pw=c$) to spin-sector equality ($APw=Ac$) reduced endpoint counting variance by factors of 3.39 to 7.37 on existing compiled circuits. Once counting noise shrinks, shared calibration fluctuations and out-of-sector preparation loss govern uncertainty intervals: ignoring shared calibration covariance left nominal 95\% intervals far too narrow (19/40 hits on LiH and 10/40 on \bh{} at 16M shots), whereas propagating the fixed-plan covariance restored 39/40 on LiH and exposed the residual loss bias on \bh.

On \bh, a penalty on calibration sensitivity narrowed the intervals around a biased estimate. In 40 fresh Guadalupe simulations, root coverage fell from 36 to 22 hits. Constraining the single-electron loss states as well reduced the loss shift below 0.001 mHa, brought coverage to 38 hits and lowered sampled RMSE to 0.192 mHa. The sampled MSE interaction was $-0.069$ mHa$^2$ (95\% interval $[-0.107,-0.033]$). Paired sampled MSE reductions were clear for LiH and \bh{} and remained unresolved for water and fresh \hf.

The Boston simulations illustrate the trade-off between accuracy and interval width. Loss constraints alone gave the most root hits in the held-out and fresh cohorts (38 and 37 of 40). Adding the calibration penalty reduced mean widths from 0.743 to 0.419 mHa and from 0.744 to 0.420 mHa, respectively. The combined fit had the lowest sampled RMSE in both cohorts (0.140 and 0.135 mHa), with 36 and 35 hits. Forty families cannot reliably distinguish 90\% from 95\% coverage. The three families with incomplete graphs in each cohort retained positive mean errors.

The Kingston data isolate sensitivity to the fitted gate correction. Holding the second run's observations and weights fixed, the product estimate moved from $+0.962$ mHa above the root with the single-depth fit to $0.405$ mHa below it with the depth-one extrapolation. Layout, timing, calibration, shot counts and probes changed together across runs. These data cannot establish a layout effect or distinguish coherent error from drift and other sources of model mismatch.

In 200 additional Boston simulations the combined fit reduced predicted RMSE relative to Off but covered only 91\% of roots. Protection followed the support of the leakage. Tripling the modeled loss rate had little effect, whereas losing two electrons left substantial bias. The penalty and the constraints therefore address different sources of error.

The primary benchmarks used a Hartree--Fock determinant. With a two-determinant endpoint the sector advantage shrank, and the planner still used HF moments. A correlated reference would require testing the constraints on a larger loss space and accounting for nonzero $X/Y$ expectations. A hardware coverage study would require independent epochs on a fixed layout and separate histograms for each randomization.

\newpage
\begingroup\footnotesize\linespread{0.89}\selectfont
\newcommand{\doi}[1]{\href{https://doi.org/#1}{\texttt{doi: #1}}}

\endgroup
\newpage
\head{S1\quad Molecular banks and classical costs}
All four systems use STO-3G, a restricted Hartree--Fock (HF) reference, interleaved $\alpha$ and $\beta$ spin orbitals, a Jordan--Wigner encoding and equal spin populations. Distances are in \AA. Indexing starts at zero. The first $N_{\rm e}$ spin orbitals of the active register are occupied. The HF bit string, with qubit zero at the left, is $1111110000$ on water and $11110000$ otherwise. Nuclear and frozen-core offsets are included in the supplied Hamiltonians.

\textbf{Stretched water.} O is at the origin. The H coordinates are $(0.5548,1.7858,0.5088)$ and $(1.2136,-0.4766,-1.4338)$. Freeze spatial orbitals 0 and 1. Retain six electrons in orbitals 2 through 6. The fixed-spin sector dimension is $\binom53^2=100$.

\textbf{Stretched \hf.} Four H atoms lie on a line at uniform spacing 1.8. All four electrons and four spatial orbitals are active. This and the next two sectors have dimension $\binom42^2=36$.

\textbf{Packet banks.} For water and \hf{} the classical candidate pool spans the spin sector. Starting from HF, solve the projected problem and form the residual $(H-E)\psi$. Divide componentwise by $\mathrm{diag}(H)-E+\mu$, orthogonalize twice, retain the 16 largest components in magnitude and reorthogonalize for the next solve. Six corrections augment HF. The measurement generators encode the retained packets by linear combinations of determinant transitions. Dropping a reference component preserves the span because the identity is already present.

The shift grid in Ha is $0,0.01,0.025,0.05,0.1,0.25,0.5,1,2$. Selection minimizes the untruncated projected energy. The frozen shifts are 2 for water and 0.25 for \hf. One complete seven-direction run of the \href{\repo/benchmarks/run_preconditioned_expansion.py}{reference expansion} applies the sector Hamiltonian $1+\cdots+7+6+2=36$ times, including final diagnostics. Rebuilding nine full shift trials and one retained packet run thus costs 360 applications per bank if no trial breaks down. This is an operation count for reconstruction. It excludes the broader research search, molecular integrals, diagonal construction and compilation. The \href{\repo/benchmarks/configs/prd_case_finite_shot_bases.json}{frozen packet file} fixes the orbital gauge, Hamiltonian, determinant masks and amplitudes.

\textbf{LiH and \bh.} LiH has bond length 1.5949 with the lowest four canonical orbitals active and no frozen electrons. Rank the 35 nonreference determinants by decreasing $|H_{j,\rm HF}|$, breaking ties by ascending mask. Keep the first six. Linear H--Be--H has Be at the origin and H atoms at $z=\pm1.3264$. Freeze Be $1s$ and retain the next four orbitals. Keep all four determinants with $|H_{j,\rm HF}|>10^{-12}$ Ha. Thus each needs one coupling column for selection. Both use four active electrons. See the \href{\repo/benchmarks/data/lih_sto3g_r1.5949_cas4e4o.provenance.json}{LiH} and \href{\repo/benchmarks/data/beh2_sto3g_r1.3264.provenance.json}{\bh} integral records.

\textbf{Cost boundary.} This is a measurement benchmark after classical preselection. The simulator constructs dense $2^n$ matrices for checks, diagonalizes sector and bank matrices and compiles Pauli readers into graph settings. Its classical work and labeled offline trials are outside each shot budget. Historical wall times for the complete chemistry pipeline were not recorded. Exact classical solutions are practical at these dimensions.

\newpage
\head{S2\quad Intervals and independent validation}
\textbf{Ratio curvature.} Writing $R,D$ for local means, the leading contribution of centered fluctuations to ratio bias is
\[
 \frac{R\,\operatorname{Var}(\widehat D)-D\,\operatorname{Cov}(\widehat R,\,\widehat D)}{D^3}.
\]
We substitute measured moments and propagate the denominator and quotient gradients through the same calibration frequencies. This estimates curvature of the division only. It omits nonlinear bias of fitted inverses and dependence on selection. Across 1,120 original learned-block evaluations, none failed the $\widehat D>0.05$ check. The smallest denominator was 0.9877. The largest relative SE was 0.417\% and the largest absolute estimated ratio bias was 0.00578 mHa.
\begin{center}\small
\setlength{\tabcolsep}{4.8pt}\begin{tabular}{lrrrrrr}\toprule
Bank & Min & 5th & Median & 95th & RMSE 95\% CI & Hit rate 95\% CI\\\midrule
\water & 0.9912 & 0.9939 & 0.9982 & 1.0043 & $[0.883,1.355]$ & $[0.644,0.909]$\\
\hf & 0.9911 & 0.9960 & 0.9997 & 1.0043 & $[0.715,1.047]$ & $[0.796,0.984]$\\
LiH & 0.9998 & 0.9999 & 1.0000 & 1.0001 & $[0.348,0.579]$ & $[0.912,1]$\\
\bh & 0.9994 & 0.9996 & 1.0000 & 1.0004 & $[0.279,0.419]$ & $[0.912,1]$\\\bottomrule
\end{tabular}
\end{center}
At 16M, the first four columns summarize $\widehat D$. The final columns give family bootstrap bounds on RMSE (mHa) and exact binomial bounds on $\Pr(|\widehat E-E_*|\le1.6\,\mathrm{mHa})$. All bootstrap intervals use 10,000 percentile resamples. Budgets within a family share the pilot and calibration.

\smallhead{Absolute versus scaled calibration}
For each fixed bank and budget, let $s_i=\max(0.01\,\mathrm{mHa},\sqrt{\widehat V_i})$. For the normalized interval use the 38th smallest of $|\widehat E_i-E_*|/s_i$ on the same 39 families and multiply by $s$ for the new trial. The positive floor is identical for calibration and prediction. This common score rule preserves the exchangeable rank argument. No floor was active. Families 500--539 are independent of both earlier sets. At 16M under the original allocation we obtain
\begin{center}\small
\begin{tabular}{lrrrrr}\toprule
Bank & Cov. hits & Absolute & Scaled & Width change & 95\% interval\\\midrule
\water & 36 & 38 / 4.227 & 37 / 4.162 & $-0.064$ & $[-0.087,-0.041]$\\
\hf & 38 & 39 / 3.330 & 39 / 3.270 & $-0.059$ & $[-0.075,-0.043]$\\
LiH & 38 & 34 / 2.108 & 38 / 2.440 & $+0.333$ & $[0.178,0.490]$\\
\bh & 36 & 40 / 1.442 & 40 / 1.500 & $+0.059$ & $[0.009,0.110]$\\\bottomrule
\end{tabular}
\end{center}
Conformal entries give root hits out of 40 / mean full width in mHa. The paired width intervals condition on the training scores. The two variants share the same calibration data. The LiH gain came with wider intervals. Neither variant uniformly dominated.

\textbf{Allocation details.} For a pilot in $[1,10]$M we divide remaining shots in proportion to the square roots of the fitted coefficients, fixing any binding floors and repeating. Floors are 1M endpoint, 160k assignment and 5k per refresh branch. We minimize over the pilot, round to four equal stages and pay integer counts from the remaining endpoint budget. S5 checks the effect of fitting at the paid endpoint count. Both policies share hidden conditions and early probes. The scaled interval above was evaluated only on the original policy.

\newpage
\head{S3\quad Controlled interventions on \bh}
\textbf{Oracle experiment.} At 16M we cross two directions (pilot, exact), three assignment inverses (fitted, population with calibration loss, exact physical channel), three gate corrections (fitted, exact active, exact active plus spectators), two endpoint preparations and two readouts of the estimator (sampled, ratio of expectations). We retain the original training data and measured setting counts, refitting weights for the exact direction. The clean endpoint uses new draws. For a parity with $k$ odd overlaps with propagated ZZ masks, exact spectator inversion multiplies by $\cos(0.08)^{-k}$. Under the fitted gate correction and original direction the mean errors with population and exact readout at the level of expectations are $+0.233$ and $+0.287$ mHa. With every correction exact, no loss and the exact direction, the residual is below $10^{-7}$ mHa in every family.

\textbf{Readout stress.} Here we hold the original pilot, plan, refresh counts and endpoint allocation fixed. We draw a new assignment register and endpoints for each row. These are conditional stress tests outside the common-cost comparison. P and R are pooled edge precision and recall. Exact counts recovered partitions. The condition number is the worst fitted block 2-norm condition number. The final columns give learned, singleton and ideal-mask RMSE (mHa), then learned covariance hits out of 40.
\begin{center}\small
\footnotesize\setlength{\tabcolsep}{4.5pt}\begin{tabular}{lrrrrrrrr}\toprule
Scenario & P & R & Exact & Cond. & Learned & Single & Mask & Hits\\\midrule
Original & 1.000 & 1.000 & 40 & 1.29 & 0.313 & 1.239 & 0.252 & 35\\
Edges $\times0.25$ & -- & 0.000 & 0 & 1.16 & 0.422 & 0.422 & 0.193 & 16\\
Edges $\times0.5$ & 1.000 & 0.965 & 34 & 1.29 & 0.395 & 0.696 & 0.210 & 29\\
Edges $\times1.5$ & 1.000 & 1.000 & 40 & 1.28 & 0.355 & 1.799 & 0.245 & 34\\
Four + four & 1.000 & 0.667 & 0 & 1.28 & 0.776 & 1.194 & 0.199 & 13\\
Five + three & 1.000 & 0.800 & 0 & 1.29 & 0.823 & 1.241 & 0.225 & 21\\
Six + two & 1.000 & 0.763 & 0 & 1.28 & 0.745 & 1.295 & 0.195 & 19\\
External bit & 1.000 & 0.833 & 0 & 1.29 & 0.356 & 1.224 & 0.204 & 31\\
Rate drift & 1.000 & 1.000 & 40 & 1.29 & 3.760 & 4.308 & 6.500 & 0\\
40k register & 1.000 & 1.000 & 40 & 1.29 & 0.674 & 1.275 & 0.521 & 37\\
80k register & 1.000 & 1.000 & 40 & 1.29 & 0.613 & 1.182 & 0.405 & 35\\
160k register & 1.000 & 1.000 & 40 & 1.29 & 0.412 & 1.230 & 0.239 & 34\\\bottomrule
\end{tabular}
\end{center}
No edge survived at quarter strength. Doubling the original perturbation gave negative probabilities for some triples. For chains longer than three, an equal mixture of alternating pair matchings with doubled pair perturbations preserves each edge marginal. The six-site chain bridges both triples. The external bit triggers a 0.004 extra flip in another block when set. Drift raises endpoint readout rates by 20\% after calibration. Omitting each requested mask $X$ independently with probability 0.001 raises original-row mask RMSE to 0.850 mHa and yields zero covariance hits.

\textbf{Planning and leakage.} Matching counting covariance to the fitted block or mask channel while retaining the product calibration penalty changes RMSE from 0.352 to 0.342 and 0.224 to 0.214 mHa in separate paired simulations. Adding $0.001^2\|L(Pw-c)\|^2/4$ for the four single-loss determinant diagonals cuts the mean residual-operator discrepancy per determinant (RMS) from 0.194 to 0.043 Ha for blocks. Yet RMSE rises to 0.430 and 0.309 mHa, respectively. Matching the target on leaked inputs need not make its energy close to the bank root.

\newpage
\head{S4\quad From a bank to measured scores}
\textbf{Matrix elements.} Write $|F\rangle$ for the Hartree--Fock determinant and $G_j|F\rangle$ for each bank vector, with $G_0=I$. Expand the following operators classically in Pauli words $W_\ell$, including the identity.
\[
 G_i^\dagger H_{\rm mol}G_j=\sum_\ell h_{ij\ell}W_\ell,\qquad
 G_i^\dagger G_j=\sum_\ell s_{ij\ell}W_\ell .
\]
Here $H_{\rm mol}$ acts on the active register. Multiplying the common real expectations $\langle F|W_\ell|F\rangle$ by the complex coefficients gives every entry of $H$ and $S$, including the off-diagonals. Thus the trial vectors and their superpositions need no separate preparation. Contracting the coefficient arrays with $v$ gives the endpoint targets.

\textbf{A setting and its readers.} Start in $|0^n\rangle$, apply $X$ on the first $N_{\rm e}$ sites, apply a Clifford $C_g$ and measure all sites in $Z$. Sorted insertion~\cite{sorted} groups words that commute within each two-site block. Local basis changes and CZ gates on pairs $(0,1),(2,3),\ldots$ diagonalize the group. A reader $(g,\ell)$ exists when
$C_gW_\ell C_g^\dagger=\sigma_{g\ell}Z^{m_{g\ell}}$.
Its ideal score is $\sigma_{g\ell}(-1)^{m_{g\ell}\cdot y}$ on outcome $y$. All readers of a setting use the same shots. For example, setting zero of \bh{} applies $H$ on the odd site, CZ, then $H$ on both sites of each pair. The file \texttt{beh2\_settings.json} lists all 32 circuits, signs and parity masks with qubit zero first.

\textbf{Active probes.} An anchor is a location sampled before planning, here site zero and pair $(0,1)$. Refresh repeats the probes at every site and pair. We simulate two binomial branches per location, preparing the observed site in zero or one and reading it in $Z$ after a nominal identity sequence. For a pair the observed site is the even one. At local rate $\gamma$ the contrast survival is $(1-4\gamma/3)^{128}$ for 128 one-site gates and $(1-16\gamma/15)^{128}$ for 64 CZ gates. Each CZ carries two attenuation factors as a routing cost model. No physical route or pulse sequence is simulated.

With survival $u$, $f=(1-u)/2$ and preparation loss $\ell=0.001/N_{\rm e}$, the branch error probabilities are $a_i+d_i f$ and $b_i+d_i(f+\ell u)$. Fit the inverse log attenuation as $\widehat\lambda=L^{-1}\log[\widehat d_i/(1-\widehat e_0-\widehat e_1)]$ for depth $L=128$ or 64. A nonpositive contrast or determinant invalidates the fit. A reader with exposure counts $h$ gets factor $\exp(h^\top\widehat\lambda)$, counting gates intersecting its backward Pauli support.

\textbf{Planning matrix.} Let $\theta$ collect the $2n$ singleton rates and four early branch error frequencies. Let $\mu_r(\theta)$ be the mean signed, product-corrected reader score including the exposure factor, with the forward outcome law held fixed. Then
\[
 U_{rk}=\sqrt{\theta_k(1-\theta_k)/M_k}\,\partial_{\theta_k}\mu_r,
 \qquad U\in\mathbb R^{n_{\rm readers}\times(2n+4)} .
\]
The derivative includes the dependence of both anchor fits on the first site. We use $M_k=160{,}000$ per singleton rate and 20,000 per early branch in the original design. This diagonal approximation guides planning. Section 5 uses the full register covariance and refreshed local fits for inference.

\begin{center}\footnotesize
\begin{tabular}{lll}\toprule
Fixed choice & Value & Purpose\\\midrule
Pilot & $4\times980$k, 25\% range guard & Protect small estimated variances\\
Gap floor & 0.05 Ha & Cap near-degenerate transition weights\\
Ridge bounds & $[0.025,0.35]$ & Limit rank noise and shrinkage\\
Endpoint guard & 2 per setting, 5\% of surplus & Retain support across three updates\\
Edge rule & Covariance $>0.00052$, cap 3 & Limit block size and spurious merges\\
Single loss & 0.001 per HF preparation & Test sensitivity outside the sector\\
\bottomrule\end{tabular}
\end{center}
{\small These are design choices. Planted edges have expected flip covariance 0.0013, so the edge threshold, set knowing the generator, is 0.40 times their strength. S3 tests weak and oversized clusters. We did not tune the thresholds on the held-out families or establish optimality.}

\newpage
\head{S5\quad Allocation and baseline sensitivity}
\textbf{Which baseline?} Table~\ref{tab:costs} uses families 343--382. Section 8 uses families 500--539 with new draws under the same original policy. The registered producer samples assignment before early probes and draws the lower-budget endpoints before 16M. The validation routine draws early probes first and goes directly to 16M. Even the same family key gives different realizations. After aligning those streams, energy errors, counting SEs, denominators and selection errors matched the producer to absolute tolerance $10^{-8}$ on all 40 validation keys for each of LiH and \bh.
\begin{center}\small
\begin{tabular}{lrrrrr}\toprule
LiH, original policy & RMSE & Mean & Median $|e|$ & Max $|e|$ & Top three\\\midrule
343--382, registered & 0.466 & $+0.017$ & 0.276 & 1.249 & 43.7\%\\
500--539, validation & 0.740 & $+0.234$ & 0.502 & 2.384 & 44.6\%\\
500--539, registered order & 0.572 & $+0.053$ & 0.353 & 1.519 & 39.5\%\\\bottomrule
\end{tabular}
\end{center}
Here $e=\widehat E-E_*$ in mHa. The largest three absolute errors account for similar shares of squared error in the first two cohorts. The median also increased. The largest validation misses (511, 525 and 512) all recovered the graph and had selection errors below 0.081 mHa. Excluding these three pairs gives 0.573 versus 0.396 mHa for the original and rescaled policies. This descriptive check addresses sensitivity to extreme observations. The S2 bootstrap interval estimates uncertainty in RMSE and is not a prediction interval for another cohort.

\smallhead{Fitting the weights at the paid endpoint count}
In Section 8 the original solver subtracts fixed calibration costs from the available budget before the three updates. For LiH this fits at 11.156M and rescales to 6.732M. For \bh{} the corresponding counts are 13.940M and 8.223M. Rescaling changes the balance of counting and calibration costs. We repeated the allocation with the paid endpoint count throughout. Each arm costs 16M, including the 80k early probes.
\begin{center}\small
\begin{tabular}{lrrrr}\toprule
Bank & Original RMSE & Refit RMSE & $\Delta\mathrm{MSE}$ & 95\% interval\\\midrule
\water & 1.248 & 0.803 & $-0.911$ & $[-1.643,-0.290]$\\
\hf & 0.791 & 0.823 & $+0.053$ & $[-0.330,+0.438]$\\
LiH & 0.740 & 0.402 & $-0.386$ & $[-0.713,-0.138]$\\
\bh & 0.314 & 0.189 & $-0.063$ & $[-0.097,-0.032]$\\\bottomrule
\end{tabular}
\end{center}
Units follow Section 8. The water interval now excludes zero. Changing counts also changes the sampled endpoint histograms, so the difference between 0.994 and 0.803 cannot be attributed to weight fitting alone. Against the registered-order baseline on the same new keys the paired MSE intervals were $[-0.340,-0.022]$ for LiH and $[-0.143,-0.039]$ for \bh. We did not assess coverage for the changed allocations. S6.1 keeps the original counts. The 39 labeled training families used to fit the allocation coefficients are an additional offline cost shared with the conformal exercise.

\textbf{Replay limits.} The archive includes shot receipts and per-family digests. Strict replay can depend on floating-point libraries and processor behavior. Dense finite differences on a four-qubit case check numerator and denominator propagation and ratio curvature for all four arms. Site order in the Guadalupe extract is $0,1,2,3,4,5,7,8,9,10$, truncated to eight for the smaller systems.

\newpage
\head{S5.1\quad Separating two sources of variation}
\smallhead{Does the water gain survive averaging over endpoint shots?}
For families 500--539 we replayed all three water plans. Each reproduced its archived sampled errors and denominators within $10^{-7}$. We then fixed each plan's pilot, calibration, direction, shift, coefficients and counts and replaced the last draw by its exact noisy outcome law. The rescaled and refitted plans also share all pre-endpoint data. The original allocation uses different calibration and pilot budgets.

\begin{center}\small
\setlength{\tabcolsep}{5pt}
\begin{tabular}{lrrrrr}
\toprule
Plan & Shots (M) & Sampled RMSE & Population RMS & Counting SD & Predicted RMSE\\
\midrule
Original & 11.080 & 1.2476 & 0.4800 & 0.9694 & 1.0817\\
Rescaled & 11.572 & 0.9941 & 0.5221 & 0.9491 & 1.0832\\
Refit & 11.572 & 0.8032 & 0.5203 & 0.9491 & 1.0823\\
\bottomrule
\end{tabular}
\end{center}
{\small Shots count endpoint measurements. Errors are in mHa. Population RMS uses $\bar{E}-E_*$, counting SD is $\sqrt{\mathrm{mean}(V_{\rm shot})}$ and predicted RMSE combines them in quadrature (Section 2.1). The ratio uses exact score means with a first-order counting correction to MSE.}\par

The 4.4\% increase in endpoint shots alone would multiply counting SD by $\sqrt{11.080/11.572}=0.979$ at unchanged efficiency. The observed drop of 0.020 mHa agrees with this estimate, but a larger population error offsets it. Neither alternative shows a resolved advantage over Original once endpoint noise is averaged out.

\begin{center}\small
\begin{tabular}{lrr}
\toprule
Contrast & Predicted $\Delta\mathrm{MSE}$ & Paired 95\% interval\\
\midrule
Rescaled minus Original & $+0.0032$ & $[-0.0822,+0.0877]$\\
Refit minus Original & $+0.0014$ & $[-0.0837,+0.0860]$\\
Refit minus Rescaled & $-0.0018$ & $[-0.0026,-0.0011]$\\
\bottomrule
\end{tabular}
\end{center}
{\small Differences are in mHa$^2$. Pointwise percentile intervals use 10,000 paired family resamples.}\par

Refitting improves predicted RMSE by only 0.0008 mHa relative to rescaling. The much larger sampled difference of 0.191 mHa arises mainly from the endpoint draws.

\smallhead{How unusual are the LiH baselines?}
With the registered draw order, sampled RMSE was 0.466, 0.572 and 0.729 mHa for families 343--382, 500--539 and 1200--1239. For 40 independent centered Gaussian errors of common SD $\sigma$, the delta method gives an RMSE standard error of $\sigma/\sqrt{80}$. Using the 0.591 mHa RMS assignment SE as a rough scale gives 0.066 mHa, or a central range near 0.46--0.72 mHa. The highest value lies just above it.

Assignment SE is only one component, and permuting the graph across asymmetric sites changes the variance. The 120 pooled errors have RMSE 0.599 mHa. Drawing 40 errors with replacement 10,000 times gave central 95\% limits of 0.426 and 0.792 mHa, spanning all three estimates. This descriptive calculation reuses the cohorts. It illustrates variability without testing whether their error laws coincide.

\newpage
\head{S6\quad Reweighting and independent checks}
\textbf{Building the penalty.} Index readers by $r$ and let $T_r(y)$ denote a signed, gate-corrected score after learned block inversion. For a planning law $p_g$ use the covariance of all scores in the same setting. For empirical frequencies multiply it by $N_g/(N_g-1)$ and use the score ranges in Section 2. The adaptive pilot can still bias empirical moments. Let $J$ differentiate the score means with respect to the learned local assignment entries, singleton rates and refresh frequencies, keeping $p_g$ fixed. For input string $x$ let $F_x$ map the assignment output frequencies to the local parameters, including singleton rates. Uniform marginalization weights each local column of a $k$-site block by $2^{k-n}$. With observed frequencies $p_x$ and stratum sizes $M_x$,
\[
 \Sigma_{\rm reg}=\sum_x F_x
 \frac{\mathrm{diag}(p_x)-p_xp_x^\top}{M_x}F_x^\top,\qquad
 UU^\top=J\,\mathrm{diag}(\Sigma_{\rm reg},\Sigma_{\rm refresh})J^\top .
\]
We factor the register covariance in these local coordinates and append independent binomial refresh columns. This retains cross terms between the gate and block fits. For every refit we checked the resulting ratio variance at the population endpoint against direct differentiation through the full register. The graph is fixed in both calculations. As shown in Section~2, when $R$ and $D$ share the same planning matrix $M$ and constraint matrix $B$, the separate solutions $w(b_R)-\omega w(b_D)$ minimize the same quadratic form for $b_R-\omega b_D$ to first order; this still does not guarantee optimal nonlinear RMSE or optimal shot allocation.

\textbf{Paired comparison.} Both plans below use the same direction and observations. The alternative combines finite-pilot coupling and both full loss constraints. We compare it with the original early plan, including all three of the original allocation updates. Each row contains 40 families. Fresh families 1200--1239 repeat the registered simulation order with new seeds on the eight-qubit banks.
\begin{center}\footnotesize
\setlength{\tabcolsep}{3.6pt}
\begin{tabular}{llccccrr}
\toprule
 & & \multicolumn{2}{c}{Predicted RMSE} & \multicolumn{2}{c}{Sampled RMSE} & \multicolumn{2}{c}{95\% interval for $\Delta\mathrm{MSE}$}\\
\cmidrule(lr){3-4}\cmidrule(lr){5-6}\cmidrule(lr){7-8}
Cohort & Bank & Original & Both & Original & Both & Predicted & Sampled\\
\midrule
Initial & \water & 1.119 & 1.087 & 1.128 & 1.123 & $[-0.129,-0.014]$ & $[-0.312,+0.284]$\\
Initial & \hf & 0.834 & 0.774 & 0.886 & 0.781 & $[-0.122,-0.071]$ & $[-0.324,-0.031]$\\
Initial & LiH & 0.457 & 0.309 & 0.466 & 0.305 & $[-0.228,-0.014]$ & $[-0.254,-0.013]$\\
Initial & \bh & 0.346 & 0.223 & 0.349 & 0.205 & $[-0.122,-0.027]$ & $[-0.132,-0.034]$\\
Fresh & \hf & 0.860 & 0.802 & 0.736 & 0.694 & $[-0.147,-0.052]$ & $[-0.176,+0.054]$\\
Fresh & LiH & 0.717 & 0.256 & 0.729 & 0.254 & $[-0.791,-0.204]$ & $[-0.863,-0.196]$\\
Fresh & \bh & 0.298 & 0.191 & 0.301 & 0.192 & $[-0.083,-0.023]$ & $[-0.087,-0.023]$\\
\bottomrule

\end{tabular}
\end{center}
{\small RMSE is in mHa. Both interval columns give pointwise 95\% percentile limits for $\Delta\mathrm{MSE}$ (both minus original, mHa$^2$) using the same 10,000 paired family resamples. Sampled RMSE uses one common endpoint histogram per family; predicted RMSE integrates counting noise to first order while keeping realized calibration errors through the population ratios.}\par

Both predicted and sampled intervals confirm MSE reductions on LiH and \bh{} in both cohorts. On fresh \hf, predicted $\Delta\mathrm{MSE}$ excludes zero ($[-0.147,-0.052]$ mHa$^2$), whereas sampled $\Delta\mathrm{MSE}$ includes zero ($[-0.176,+0.054]$ mHa$^2$), leaving the finite-sample \hf{} gain unresolved. Across the 40 fresh pairs per bank, Both reduced absolute error in 24 (\hf), 34 (LiH) and 27 (\bh) families. On initial water (no fresh cohort exists for this contrast), adding constraints lowered predicted RMSE by 0.032 mHa and sampled RMSE by 0.004 mHa ($1.1276\to1.1233$; sampled $\Delta\mathrm{MSE}$ $[-0.312,+0.284]$ mHa$^2$), so we prioritized the eight-qubit banks for fresh validation. Section~10.2 tests \bh{} under 2026 IBM Boston rates; S5 examines LiH baseline variation, and S6.1 checks fixed-plan intervals under calibration reuse.

\newpage
\head{S6.1\quad Coverage after reweighting}
For the 40 fresh families per bank in S6 we compute the fixed-plan covariance interval
\[
\widehat E\pm1.96\sqrt{\widehat V_{\rm shot}+\widehat V_{\rm reg}+\widehat V_{\rm refresh}}
\]
from the observed histograms, holding the selected direction, graph and weights fixed in the derivatives (Section~5). As noted in Section~5, differentiating $APw=Ac$ gives $AP\,\mathrm{d}w=0$, so the omitted weight derivative vanishes under ideal correction but can be nonzero under misspecification or loss. Neither the known root nor population moments enter the interval. The coverage check is exploratory.

\begin{center}\small
\setlength{\tabcolsep}{5pt}
\begin{tabular}{lrrrrrrr}
\toprule
 & \multicolumn{2}{c}{Original} & \multicolumn{5}{c}{Coupling and loss constraints (Both)}\\
\cmidrule(lr){2-3}\cmidrule(lr){4-8}
Bank & $E_*$ & Width & Shot & $E_*$ & $E(v)$ & Width & 95\% bounds\\
\midrule
\hf & 39 & 2.952 & 39 & 39 & 40 & 2.924 & $[0.868,0.999]$\\
LiH & 37 & 2.426 & 34 & 38 & 39 & 0.951 & $[0.831,0.994]$\\
\bh & 35 & 0.964 & 26 & 38 & 38 & 0.846 & $[0.831,0.994]$\\
\bottomrule
\end{tabular}
\end{center}
{\small Counts are hits out of 40. Shot uses counting uncertainty alone for $E_*$. All other counts use covariance intervals. Widths are mean full widths in mHa. Bounds are exact pointwise binomial limits for coverage of $E_*$ by Both.}\par

\smallhead{Which part of the refit matters?}
All four fits below use the same pilot moments, counts, endpoint records and calibration (Table~\ref{tab:fourway} in Section~8.1 isolates the \bh{} row with loss shifts and widths). Off omits both interventions. On adds the shared penalty alone. Loss adds only the two sets of diagonal constraints. Both combines them.
\begin{center}\small
\setlength{\tabcolsep}{4pt}
\begin{tabular}{lrrrrrrrr}
\toprule
 & \multicolumn{4}{c}{Sampled RMSE (mHa)} & \multicolumn{4}{c}{Covariance hits for $E_*$}\\
\cmidrule(lr){2-5}\cmidrule(lr){6-9}
Bank & Off & On & Loss & Both & Off & On & Loss & Both\\
\midrule
\hf & 0.789 & 0.755 & 0.844 & 0.694 & 38 & 39 & 38 & 39\\
LiH & 0.743 & 0.362 & 0.759 & 0.254 & 35 & 34 & 36 & 38\\
\bh & 0.333 & 0.332 & 0.327 & 0.192 & 36 & 22 & 37 & 38\\
\bottomrule
\end{tabular}
\end{center}
On \bh, coupling alone narrows the mean interval from 1.086 to 0.652 mHa while leaving a $+0.286$ mHa mean loss shift. Coverage drops to 22/40. With loss constraints the shift is below 0.001 mHa in magnitude for either fit. Coupling then reduces mean calibration variance from 0.1303 to 0.0390 mHa$^2$ and mean width from 1.429 to 0.846 mHa, giving a sampled MSE interaction ($\mathrm{Both}-\mathrm{Loss}-\mathrm{On}+\mathrm{Off}$) of $-0.069$ $[-0.107,-0.033]$ mHa$^2$. On LiH the corresponding interaction is $-0.091$ $[-0.252,+0.053]$ mHa$^2$.

\smallhead{Does reusing calibration distort coverage?}
Both uses the same assignment and refresh frequencies for $UU^\top$, correction and uncertainty. We simulated a second independent calibration at the same hidden rates and drift (320k assignment and 480k refresh shots). Each diagnostic costs 16.8M. Both keep the original pilot, direction, allocation and endpoint draws.

Replacing only the penalty with the second fit gave 39, 38 and 39 root hits in table order. Only one \bh{} miss became a hit. Instead retaining the original weights and using the second fit for scoring and uncertainty gave 39, 38 and 36 hits. LiH lost two hits and gained two. \bh{} lost three and gained one. Neither check shows a consistent coverage gain from separation. Forty trials cannot exclude a modest reuse effect or establish nominal coverage, and graph selection and pilot estimation remain unpropagated sources of uncertainty.

\newpage
\head{S7\quad Kingston acquisition and uncertainty}
We used Qiskit 2.6.3 and Qiskit IBM Runtime 0.52.1 on \texttt{ibm\_kingston}, a 156-qubit Heron r2 processor. We prepared the HF bit string, with logical site zero most significant, and used software Pauli randomization around CZ gates in the repeated two-qubit probes and endpoint circuits. The assignments used the first eight columns of the strength-three array in Section~10.1. Each depth used two branches (intended zero and one), each with 8,192 shots. Both epochs used one-qubit depth 128 and two-qubit depth 64, giving four branches. Epoch~2 added two branches at two-qubit depth 2. Each randomized two-qubit branch used 16 circuits of 512 shots.

\begin{center}\small
\setlength{\tabcolsep}{9pt}
\begin{tabular}{@{}lrr@{}}
\toprule
Stage & Epoch 1 (adjacent) & Epoch 2 (disjoint)\\
\midrule
Readout calibration & 131,072 & 98,304\\
Gate probes & 32,768 & 49,152\\
Pilot & 131,072 & 98,304\\
Unmasked endpoint & 393,216 & 331,776\\
TREX endpoint & 393,216 & 331,776\\
\midrule
Total & 1,081,344 & 909,312\\
\bottomrule
\end{tabular}
\end{center}
{\small\textbf{\tabno{kingstonshots} Shots by stage and epoch.} A preliminary circuit check used 12,288 shots and separate untwirled probes used 32,768. Including both checks, the experiment used 2,035,712 shots.}\par

\textbf{Epoch 1.} The layout in logical order was $[91,98,111,110,109,118,129,128]$. The assignment array and pilot each used 4,096 shots per row. We probed even targets at depth 64. Untwirled contrasts were $[0.051,-0.056,-0.455,0.771]$ and randomized contrasts were $[0.718,0.769,0.520,0.760]$. The change is consistent with a coherent error but does not identify its source. We resumed from checkpoints after a pause. The unmasked endpoint began about 13 minutes after the pilot ended. Each endpoint used 393,216 shots.

For the unrotated HF setting the frequency of a one on physical site 110 was 0.9910 in the pilot and 0.9841 in the endpoint, compared with 0.9908 in calibration for intended ones. Applying the same readout-only endpoint weights to pilot and endpoint changed the error relative to $E(v)$ from $+5.525$ to $+7.310$ mHa. This diagnostic is sensitive to changes in preparation as well as readout. The pilot also influenced the fitted weights.

\textbf{Epoch 2.} The layout $[148,149,44,45,49,50,91,98]$ had no coupling edges between pairs. Both assignment and pilot used 3,072 shots per row. Each endpoint used 331,776 shots. The same pilot-to-endpoint diagnostic changed by $+0.140$ mHa. We probed odd targets at depths 2 and 64 to match the orientation of the 36 CZ gates across the bank.

\textbf{Replay.} Both epochs ran from an uncommitted runner on top of commit 08417a9, and the archive stores no hash of it. The committed runner was revised afterwards and now records its own SHA-256. Every reported number comes from the offline verifier, not the runner. Run \texttt{check\_hardware.py} on \texttt{kingston\_hardware.json.gz}. The verifier checks histogram digests, circuit audits and shot counts before reconstructing the fixed-sector estimates and tables offline. The archive retains setting totals and mask identities. It lacks individual mask histograms.

\newpage
\head{S7.1\quad Probe fits and shared randomizations}
\textbf{Extrapolating to one CZ.} For each target let $\widehat d$ be its assignment contrast and $\widehat c_d$ the observed contrast of $H\,\mathrm{CZ}^d H$. Subtract the inferred single-qubit contribution to obtain $L(d)=\log(\widehat d/\widehat c_d)-e_d\widehat\lambda_1$, where $\widehat\lambda_1$ is the nonnegative rate from the untwirled $H^{128}$ probe. The recorded mean pulse counts in Epoch~2 are $e_2=3.59375$ and $e_{64}=34.5$. With two depths we can fit an affine curve exactly, but cannot test its functional form.
\[
 \widehat\lambda_{\rm slope}=\frac{L(64)-L(2)}{62},\quad
 \widehat\lambda_{\rm bnd}=L(2)-2\widehat\lambda_{\rm slope},\quad
 \widehat\lambda_{\rm eff1}=\max(0,\widehat\lambda_{\rm bnd}+\widehat\lambda_{\rm slope}).
\]
Single-depth and slope-only fits use the positive parts of $L(64)/64$ and $\widehat\lambda_{\rm slope}$. The first pair had intercept $-0.01933$ and slope $0.00144$. The depth-one sum was negative and clipped to zero. The other intercepts were $0.03462,0.01210,0.01969$. An intercept alone does not identify a physical loss channel.

\begin{center}\footnotesize
\setlength{\tabcolsep}{4.2pt}
\begin{tabular}{lrrrr}
\toprule
 & \multicolumn{2}{c}{As measured ($c_{1,1}=0.300$)} & \multicolumn{2}{c}{$q_1$ median 1Q sensitivity}\\
\cmidrule(lr){2-3}\cmidrule(lr){4-5}
2Q probe estimator & Product / learned & TREX & Product / learned & TREX\\
\midrule
Single-depth ($d=64$) & $+0.962\pm0.280$ & $+1.208\pm0.303$ & $+1.564\pm0.279$ & $+1.804\pm0.303$\\
Two-depth slope ($d=2,64$) & $+0.970\pm0.280$ & $+1.216\pm0.304$ & $+1.588\pm0.280$ & $+1.829\pm0.303$\\
Two-depth depth-1 ($\lambda_{\rm bnd}+\lambda_{\rm slope}$) & $-0.405\pm0.296$ & $-0.165\pm0.318$ & $-0.029\pm0.305$ & $+0.204\pm0.326$\\
\bottomrule

\end{tabular}
\end{center}
{\small\textbf{\tabno{kingablation} Epoch 2 sensitivity.} Bank-root errors $\pm$ one conditional SE in mHa. All rows use the same direction, weights, calibration records and endpoint histograms.}\par

On logical site 1 (physical 149), the single-qubit contrast was 0.3002 versus 0.9155--0.9736 elsewhere. IBM's snapshot for this qubit reported a single-qubit error of 0.00021 and $T_1$ and $T_2$ of 312 and 325~$\mu$s, so those calibration data would not have excluded it. Replacing its rate of 0.00933 by the remaining median of 0.00040 gives a depth-one rate of 0.00975 on the first pair. We differentiate through the observed median donor and recompute the pair derivative after clipping, retaining the shared dependence on that donor. The verifier checks the 48 input derivatives by finite differences away from ties and clipping thresholds. The exercise measures sensitivity to one substitution.

\textbf{What the error bars omit.} The pooled multinomial approximation in Section~5 treats the realized masks and gate randomizations as fixed and uses separate binomial probe marginals. It cannot estimate the variation across new randomizations. Each TREX mask was shared by 2,048 shots in Epoch~1 and 1,536 in Epoch~2. As a diagnostic, let $m_g(x)$ be the mean linearized ratio score at setting $g$ for mask $x$, using the ideal HF setting distribution, fitted product readout, ideal mask flips and the fitted correction. Enumerating all 256 masks with equal probability gives
\[
 \left[\sum_g \mathrm{Var}_x\{m_g(x)\}/K_g\right]^{1/2}
 =0.467\ \text{and}\ 0.283\ \mathrm{mHa},
\]
where $K_g$ counts mask draws. These model-based scales are comparable to the pooled total SEs of 0.283 and 0.318 mHa. Adding them directly would double count part of the pooled variance. Future runs retain each mask histogram and estimate the endpoint variance from independent mask means, replacing the pooled term.

\newpage
\head{S8\quad Analysis status and additional checks}
The protocol in the repository (commit d5a6f9e, 14 December 2026) predates the registered simulation producer. Registration here means a versioned research plan. It does not imply external registration or a prospective hardware protocol. Reusing its random draw order does not make an analysis prospective.

\begin{center}\small
\begin{tabular}{@{}p{3.45cm}p{11.6cm}@{}}
\toprule
Status & Comparisons\\
\midrule
Planned & Guadalupe four-bank budget sweep, threshold crossings, signed errors, paired controls, shot-only and split conformal intervals on 304--382.\\
Exploratory & Fixed-graph calibration covariance, sector ablation, loss and allocation contrasts, refitted weights, Boston transfer, all new families and both Kingston runs.\\
\bottomrule
\end{tabular}
\end{center}
{\small\textbf{\tabno{status} Scope of the protocol.} The original plan specifies the split into 39 calibration and 40 evaluation families. All confidence intervals here are pointwise.}\par

\textbf{Additional families.} We used the registered draw order with new family keys, matching indices across profiles. Under Boston we applied the capped channel of Section~10.2. We used one joint set of 10,000 bootstrap resamples of the 200 indices (NumPy seed 20261218) and percentile limits. Each comparison keeps all plans of a family together. The two profiles share keys and are analyzed separately.

\textbf{Pilot size.} We redrew the two-stage pilot at 1.18M using the same calibration and pilot stream keys as at 3.92M. We compare the mean squared selection error $[E(v)-E_*]^2$ without reallocating endpoint shots. The inverse-square model predicts a ratio of $(3.92/1.18)^2=11.04$. The observed ratios are 12.88 $[9.87,16.78]$ on Guadalupe and 11.87 $[9.39,15.00]$ on Boston. Both intervals contain the prediction. Two sizes cannot establish the exponent or the optimum.

\textbf{Graph uncertainty.} On each Boston family we resampled 1,250 assignment outcomes within each of the 256 input strata independently, using their empirical frequencies. Each of 200 bootstrap registers per family refits the edges, block columns and assignment-dependent gate correction at each plan's fixed weights and observed refresh and endpoint counts. We replace the assignment term in the ratio variance by the bootstrap variance, retaining the shot and refresh terms. The assignment term enters once. Mean width under Both goes from 0.416 to 0.429 mHa. Hits change from 8 to 9 among ten incomplete graphs and remain 174 among 190 exact graphs. Original remains at 100 overall. This conditional bootstrap cannot recover unseen outcomes or account for all selection effects.

\textbf{A bias allowance.} Let $R_j,D_j$ denote the ideal fitted operator diagonals for a single loss at site $j$, and $D_F$ the clean denominator. At loss probability $p=0.001$ the single-site ratio shifts are
\[
 b_j=\frac{p[R_j-(E(v)-s)D_j]}{(1-p)D_F+pD_j}.
\]
With positive denominators, any mixture over these sites has a shift between their extrema. Extend the lower interval endpoint down by $\max(0,\max_j b_j)$ and the upper endpoint up by $\max(0,-\min_j b_j)$. For Boston Original this raises hits from 100 to 195 and mean width from 0.530 to 1.021 mHa. Under Both the correction vanishes. This diagnostic uses the known HF target and the assumed loss support. It does not bound graph error, selection or coherent leakage.

\newpage
\head{S8.1\quad Misspecified leakage and correlated inputs}
\textbf{Conditions.} We keep the ordinary pilot, register, refresh, direction, weighted scores and counts for each family of Table~\ref{tab:large}. We change only the ideal endpoint input before applying the same gate, spectator and readout channels. All entries integrate endpoint probabilities and propagate the counting covariance through the ratio. They measure transfer of an existing plan. We do not retrain the plans on the modified inputs.

\begin{center}\small
\setlength{\tabcolsep}{6pt}
\begin{tabular}{llrrrrr}
\toprule
Profile & Plan & Single & Triple rate & Two losses & Fixed pair & Coherent\\
\midrule
Guadalupe & Off & 0.319 & 0.723 & 0.590 & 0.550 & 0.550\\
& Loss & 0.363 & 0.364 & 0.441 & 0.410 & 0.409\\
& Both & 0.243 & 0.243 & 0.380 & 0.382 & 0.382\\
\addlinespace
Boston & Off & 0.204 & 0.639 & 0.516 & 0.415 & 0.415\\
& Loss & 0.188 & 0.188 & 0.323 & 0.264 & 0.264\\
& Both & 0.119 & 0.119 & 0.336 & 0.323 & 0.323\\
\bottomrule
\end{tabular}
\end{center}
{\small\textbf{\tabno{mismatch} Predicted root RMSE (mHa).} Single and triple use uniform single-electron loss at probabilities 0.001 and 0.003. The last three columns have leaked population 0.001.}\par

\textbf{Leakage support.} Two losses means a uniform mixture over the six unordered pairs of occupied orbitals. Fixed pair removes the first two occupied electrons, giving $|L\rangle=|00110000\rangle$. The coherent stress uses $\sqrt{1-p}|F\rangle+\sqrt p|L\rangle$, a formal qubit preparation error across number sectors. The fixed-pair mixture has the same populations.

\textbf{Which coherences can the bank detect?} No word among the 295 has the $X/Y$ flip mask connecting $|F\rangle$ to $|L\rangle$. Thus $\langle F|W_\ell|L\rangle=0$ for every word and the ideal means agree with the mixture at every relative phase. Readout mixing and counting covariance can still distinguish their noisy statistics. Table~\ref{tab:mismatch} does not test an ideal $\sqrt p$ cross term.

As a positive control, 37 words connect $|F\rangle$ to the vacuum. At $p=0.001$ on Boston family 1600 with Original weights, the ideal ratio shifts by $+0.161$ and $-0.161$ mHa relative to the corresponding mixture at phases $0$ and $\pi$, respectively. This single-plan check demonstrates phase sensitivity, not a model for physical electron loss.

Under Boston rates the mean signed loss shift under Both is $-0.00057$ mHa at triple rate and $+0.264$ mHa for uniform two-electron loss. The latter gives a predicted MSE difference (Both minus Loss) of $+0.009$ $[-0.004,0.021]$ mHa$^2$. The ordering is unresolved. For the coherent test the difference is $+0.035$ $[0.017,0.053]$ mHa$^2$. The fixed-pair control shows that a change of support alone can produce this deterioration.

\textbf{A correlated endpoint in the target sector.} On Guadalupe we also take
\[
 |\psi(q)\rangle=\sqrt{1-q}\,|11110000\rangle+\sqrt q\,|00111100\rangle.
\]
Each determinant has two spin-up and two spin-down electrons. We remove endpoint loss in all three cases. We propagate both amplitudes through each Clifford before taking squared moduli. We compare the two HF-trained policies from Section~2.1, retaining each policy's own allocation. We checked ideal numerator and denominator agreement to $10^{-8}$ on every input. For $q=0,0.2,0.5$ the ratios of mean counting variances are 7.27 $[7.21,7.33]$, 3.52 $[3.51,3.52]$ and 3.01 $[3.00,3.01]$. The target changes with the input. These are variance comparisons, not claims about solving for a new ground state.

\newpage
\head{Glossary}\label{glossary}
{\small
\setlength{\tabcolsep}{5pt}
\begin{tabular}{@{}>{\raggedright\arraybackslash}p{4.0cm}p{11.5cm}@{}}
\toprule
Term & Meaning\\\midrule
Bank & Fixed set of trial vectors $G_j|F\rangle$ for one molecule, chosen classically (S1).\\
Bank root $E_*$ & Lowest noiseless generalized eigenvalue of the bank's $H$ and $S$. Errors are measured from it unless $E(v)$ is named.\\
Word & A Pauli string $W_\ell$ in the expansion of the bank's matrix elements (S4).\\
Setting & One circuit: prepare the HF determinant, apply a Clifford $C_g$ and read every qubit in $Z$.\\
Reader & A setting and a word whose signed parity that setting measures. A word can have several readers.\\
Score & A reader's signed parity on one outcome after readout and gate correction.\\
Family & One simulated replicate with its own readout graph, rates, drift, calibrations, pilot and endpoint draws. Methods are compared within families.\\
Pilot & The first 3.92M shots, in two halves, used to choose $v$ and $s$ and to estimate moments for planning. They never enter $\widehat E$.\\
Direction $v$, shift $s$ & Coefficients of the selected trial vector in the bank, and the centring energy. Both are frozen before the endpoint.\\
Endpoint & Fresh shots that estimate $R=v^\dagger(H-sS)v$ and $D=v^\dagger Sv$. The reported energy is \mbox{$\widehat E=s+\widehat R/\widehat D$}.\\
Selection, endpoint error & $E(v)-E_*\ge0$, from choosing $v$ with noisy pilot data, and $\widehat E-E(v)$, from counting, calibration and preparation errors.\\
Wordwise, sector constraint & Reader weights that reproduce every word coefficient ($Pw=c$), or only the operator on the fixed-spin reference sector ($APw=Ac$).\\
Assignment register & 320k calibration shots over intended input strings, used to learn the readout graph and its local inverses.\\
Learned blocks, product, masks & Readout correction by learned components of at most three qubits, by independent single-qubit inverses, or by random $X$ masks before readout (TREX).\\
Early probes, refresh & Gate-contrast probes at two anchor locations before planning (80k shots), and at every site and pair before scoring (60k per qubit).\\
Electron loss & A preparation that loses one HF electron, with probability 0.001, leaving the spin sector.\\
Coverage & Number of families, out of 40, whose interval contains the target: $E_*$ unless $E(v)$ is named.\\
Covariance, shot-only interval & $\widehat E\pm1.96\sqrt{\widehat V}$ with counting and shared calibration variance, or with counting variance alone.\\
Predicted, sampled RMSE & RMSE that integrates over the endpoint draw to first order, or that uses one sampled draw per family.\\
Off, On, Loss, Both & Reweighting at fixed counts with neither, the shared calibration penalty, the loss constraints, or both (Section 8.1, S6.1).\\
\bottomrule
\end{tabular}}

\end{document}